\documentclass[pdflatex,sn-mathphys-num]{sn-jnl}

\usepackage{graphicx}
\usepackage{amsmath,amssymb,amsfonts}
\usepackage{xcolor}
\usepackage{booktabs}
\usepackage{caption}
\usepackage{ragged2e}

\usepackage{etoolbox}
\renewcommand{\orcidlogo}{%
    \includegraphics[width=10pt]{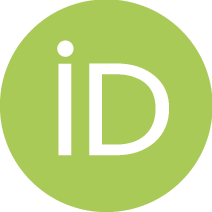}%
}

\makeatletter
\patchcmd{\@maketitle}
  {Corresponding author(s). E-mail(s):}
  {E-mail:}
  {}{}
\makeatother

\makeatletter
\patchcmd{\email}
  {\textcolor{blue}{#1};\ }
  {\textcolor{blue}{#1}}
  {}{\PackageError{sn-jnl}{Could not patch email command}{}}
\makeatother

\begin{document}

\title{Nucleon Resonance Studies from Exclusive $KY$ Photo- and Electroproduction with CLAS and CLAS12}

\author*{\fnm{Daniel S.} \sur{Carman}\textsuperscript{\orcid{https://orcid.org/0000-0002-1280-0983}}}\email{carman@jlab.org}

\affil{\orgname{Thomas Jefferson National Accelerator Facility}, \orgaddress{\city{Newport News}, \state{Virginia}, \postcode{23606}, \country{USA}}}

\abstract{\unboldmath Studies of the spectrum and structure of excited nucleon ($N^*$) states via photo- and electroproduction of exclusive reactions are important for exploring non-perturbative strong interaction dynamics. Data from the $KY$ channels are complementary to studies limited to the non-strange $\pi N$, $\eta N$, and $\pi \pi N$ final states. $KY$ photoproduction observables have been pivotal in identifying several ``missing'' higher-lying $N^*$ states not seen in other processes. Investigations of $N^*$ structure from different exclusive channels in terms of their electro-excitation amplitudes over a broad $Q^2$ range are providing essential insights into the nature of the non-perturbative strong interaction responsible for their generation. $KY$ data are necessary to provide independent cross-checks of these amplitudes. In this regard, continued development of both single-channel $KY$ and coupled-channel reaction models is essential. Data mining analysis continues from the CLAS datasets of the JLab 6-GeV era taken from 1997 to 2012 spanning $Q^2$ up to 5~GeV$^2$. In parallel, analysis is proceeding on new JLab 12-GeV era datasets collected with the CLAS12 detector spanning $Q^2$ up to 10-12~GeV$^2$ that began in 2018. This contribution provides an overview of the available $KY$ photo- and electroproduction cross sections and polarization observables from CLAS and CLAS12 with a look at recent results, ongoing analyses, and a consideration of future prospects.}


\maketitle

\section{Introduction}
\label{sec:intro}

Nucleons and their excited states are Nature's most fundamental three-body systems. Understanding how quantum chromodynamics (QCD) generates each state in the spectrum from the non-perturbative to perturbative regimes, and how the structure of each state evolves with distance scale, remains one of the central open problems of the Standard Model in the regime of strong coupling \cite{Aznauryan:2011qj,Carman:2020qmb,Carman:2023zke,Achenbach:2025kfx}. Furthermore, comparisons of hadron structure parameters deduced from the data to QCD-connected theories are essential to our understanding of these systems.

Photo- and electroproduction of exclusive meson--baryon final states provide a direct means to address these questions. Photoproduction data give access to the spectrum of states and their photocouplings, and allow for detailed insights into the underlying reaction mechanism. On the other hand, electroproduction data over a broad range of photon virtualities $Q^2$ map out the $\gamma_v p N^*$ electrocouplings, which encode the structure of the $N^*$ states and the interplay of their active degrees of freedom---an outer meson--baryon cloud and an inner core of dressed quarks---as a function of distance scale. Additionally, electroproduction data can be used to confirm the signals of new baryon states observed in photoproduction in a complementary manner. The masses and widths of the contributing states must be independent of $Q^2$, which provides a powerful consistency check across $Q^2$ bins. It may even be the case that electroproduction data can reveal evidence for higher-lying $N^*$ states that is not revealed in photoproduction processes.

The $N^*$ program has been one of the physics foundations of Hall~B at Jefferson Laboratory (JLab) since its inception. The large acceptance CLAS spectrometer~\cite{CLAS:2003umf} (1997--2012) developed for the 6-GeV era at JLab, and its successor CLAS12~\cite{Burkert:2020akg} (2018--present) developed for the 12-GeV era at JLab, were designed to measure $\gamma{_{\rm (v)}}N$ reactions over a broad kinematic range in invariant mass $W$ and $Q^2$, while spanning nearly the full center-of-mass (c.m.) angular range of the final state mesons. Among the exclusive channels studied, the strangeness channels $K^+\Lambda$ and $K^+\Sigma^0$ play a special role. Because of their higher thresholds and different isospin content, they are sensitive to higher-lying $N^*$ states ($W > 1.6$~GeV) that may couple only weakly to $\pi N$. The $KY$ channels may also be important for revealing evidence of hybrid baryon states in which gluons are an active degree of freedom. Such states are predicted from QCD in the range from 2.2--2.8~GeV. Moreover, the self-analyzing weak decay of the hyperon is a powerful mechanism to give access to recoil and beam--recoil polarization observables without requiring a dedicated polarimeter system. 

A comprehensive review of the experimental and theoretical status of the electromagnetic production of kaons on the nucleon, covering more than seven decades of work, was published earlier this year~\cite{Mart:2026tyg}. That review provides a full and complete motivation for this work and contains a complete compilation of the world's $KY$ datasets and available reaction models. In this contribution, the $KY$ programs with CLAS and CLAS12 are summarized (see Section~\ref{sec:program}), the motivation for $KY$ studies of the $N^*$ spectrum and structure is reviewed (see Section~\ref{sec:motivation}), recent results are shown (see Section~\ref{sec:results}), the current status of the analysis of new high-statistics CLAS12 data are presented to highlight their great potential (see Section~\ref{sec:rgk}), and future plans in the studies of $KY$ final states with CLAS12 are outlined (see Section~\ref{sec:future}). Finally, Section~\ref{sec:conclusions} provides a brief summary and conclusions from this contribution.

\section{The CLAS and CLAS12 \texorpdfstring{$KY$}{KY} \texorpdfstring{$N^*$}{N*} Programs}
\label{sec:program}

\subsection{CLAS Photo- and Electroproduction Data}

The CLAS detector was a large acceptance spectrometer located in Hall~B at JLab~\cite{CLAS:2003umf}. Over its lifetime, the CLAS measurement program with beam energies up to 6~GeV produced the dominant part of the world's data on exclusive $KY$ photo- and electroproduction. The spectrometer was constructed around six superconducting coils that generated a toroidal magnetic field to momentum analyze charged particles. The detector spanned polar angles from 8$^\circ$ to 142$^\circ$, while covering nearly 80\% of the azimuth. The facility was designed to operate with polarized electron and photon beams with both unpolarized and polarized targets. With electron beam operations the nominal beam-target luminosity was $1\times10^{34}$~cm$^{-2}$s$^{-1}$, while with photon beam operations the nominal tagged photon rate was $1\times10^7$~$\gamma$/s.

Table~\ref{tab:photo} summarizes the CLAS photoproduction data on $\gamma p \to K^+\Lambda$, $K^+\Sigma^0$, and $K^0_S\Sigma^+$ and on $\gamma n \to K^+\Sigma^-$ and $K^0\Lambda$. These measurements include differential cross sections~\cite{CLAS:2003zrd,CLAS:2005lui,CLAS:2009rdi,CLAS:2010aen}, induced hyperon polarization $P$ \cite{CLAS:2003zrd,CLAS:2009rdi,CLAS:2010aen,CLAS:2024bzi}, beam--recoil observables $C_x, C_z$ \cite{CLAS:2006pde,CLAS:2025azh} and $O_x, O_z$~\cite{CLAS:2016wrl,CLAS:2024bzi}, and beam and target asymmetries $\Sigma$ and $T$~\cite{CLAS:2016wrl,CLAS:2024bzi}. In total CLAS has provided $\sim$9,800 differential cross section points and $\sim$6,100 polarization observable points for $\gamma N \to KY$, amounting to roughly an order of magnitude more than the entire world data prior to the CLAS era. CLAS also measured the photoproduction of $K^{*}Y$ and $KY^*$ final states up to $W \approx 3$~GeV (see Ref.~\cite{Mart:2026tyg} for details).

\begin{table}[!htb]
\caption{Summary of CLAS $KY$ photoproduction datasets from proton and neutron (deuterium) targets detailing the observables measured for specific $KY$ final states, the kinematic range, the number of kinematic bins, and the year of publication. See Ref.~\cite{Mart:2026tyg} for the complete list of references.}
\label{tab:photo}
\centering\small
\begin{tabular}{llcccc}
\toprule
Observable & Final State(s) & $W$ (GeV) & $\cos \theta_K^{\rm c.m.}$ & $N_{\rm bin}$ & Year \\
\midrule
\multicolumn{6}{l}{\em $\gamma p \to KY$} \\
$d\sigma$ & $K^+\Lambda$, $K^+\Sigma^0$ & [1.6\,:\,2.3]  & [$-$0.9\,:\,0.9] & 1140 $\Lambda$, 1020 $\Sigma^0$ & 2004 \\
          & $K^+\Lambda$, $K^+\Sigma^0$ & [1.6\,:\,2.5]  & [$-$0.9\,:\,0.9] & 1494 $\Lambda$, 1386 $\Sigma^0$ & 2006 \\
          & $K^+\Lambda$                & [1.6\,:\,2.84] & [$-$0.9\,:\,0.9] & 2076 & 2010 \\
          & $K^+\Sigma^0$               & [1.7\,:\,2.5]  & [$-$0.9\,:\,0.9] & 2089 & 2010 \\
$P$       & $K^+\Lambda$, $K^+\Sigma^0$ & [1.6\,:\,2.3]  & [$-$0.9\,:\,0.9] & 220 $\Lambda$, 70 $\Sigma^0$ & 2004 \\
          & $K^+\Lambda$                & [1.6\,:\,2.84] & [$-$0.9\,:\,0.9] & 1707 & 2010 \\
          & $K^+\Sigma^0$               & [1.7\,:\,2.5]  & [$-$0.9\,:\,0.9] & 455  & 2010 \\
          & $K^0_S\Sigma^+$             & [1.75\,:\,2.73]& [$-$0.9\,:\,0.7] & 113  & 2013 \\
          & $K^0_S\Sigma^+$             & [1.8\,:\,2.1]  & [$-$0.8\,:\,0.7] & 21   & 2025 \\
$C_x, C_z$ & $K^+\Lambda$, $K^+\Sigma^0$ & [1.6\,:\,2.5] & [$-$0.9\,:\,0.9] & 196 $\Lambda$, 81 $\Sigma^0$ & 2006 \\
          & $K^+\Lambda$                & [1.7\,:\,3.3]  & [$-$0.85\,:\,0.95] & 410 & 2025 \\
$O_x, O_z$, $\Sigma$, $T$ & $K^+\Lambda$, $K^+\Sigma^0$ & [1.7\,:\,2.2] & [$-$0.75\,:\,0.85] & 323 $\Lambda$, 120 $\Sigma^0$ & 2016 \\
          & $K^0_S\Sigma^+$             & [1.8\,:\,2.1]  & [$-$0.8\,:\,0.7] & 21   & 2025 \\
\midrule
\multicolumn{6}{l}{\em $\gamma n \to KY$} \\
$d\sigma$ & $K^+\Sigma^-$               & [1.67\,:\,2.75]& [$-$0.85\,:\,0.85] & 396 & 2010 \\
          & $K^0\Lambda$                & [1.64\,:\,2.34]& [$-$0.7\,:\,0.8] & 225  & 2017 \\
$\Sigma$  & $K^+\Sigma^-$               & [1.7\,:\,2.3]  & [$-$0.8\,:\,0.8] & 246  & 2022 \\
$E$       & $K^0\Lambda$, $K^0\Sigma^0$ & [1.7\,:\,2.34] & [$-$0.7\,:\,0.7] & 6 $\Lambda$, 6 $\Sigma^0$ & 2018 \\
          & $K^+\Sigma^-$               & [1.7\,:\,2.3]  & [$-$0.6\,:\,0.6] & 24   & 2020 \\
\bottomrule
\end{tabular}
\end{table}

For experiments with an unpolarized target and recoil hyperon, the $KY$ electroproduction cross section in the c.m. frame can be written as~\cite{Knochlein:1995qz}
\begin{equation}
\frac{d\sigma}{d\Omega_K^{\rm c.m.}} = \sigma_{\rm U}
 + \epsilon\,\sigma_{\rm TT}\cos 2\Phi
 + \sqrt{\epsilon(1+\epsilon)}\,\sigma_{\rm LT}\cos\Phi
 + h\sqrt{\epsilon(1-\epsilon)}\,\sigma_{\rm LT'}\sin\Phi,
\label{eq:xsec}
\end{equation}
where $\epsilon$ is the virtual photon polarization parameter, $h$ is the electron beam helicity, and $\Phi$ is the angle between the lepton scattering and hadron reaction planes. Including beam, target, and recoil polarization, the reaction is described by 36 response functions~\cite{Knochlein:1995qz}. The self-analyzing hyperon decay gives access to the recoil and beam--recoil subsets of these without a polarized target, providing a rich set of constraints for reaction models.

The CLAS $KY$ electroproduction data are summarized in Table~\ref{tab:electro}. The measurements include separated structure functions $\sigma_{\rm U} = \sigma_{\rm T} + \epsilon\sigma_{\rm L}$, $\sigma_{\rm LT}$, $\sigma_{\rm TT}$, and $\sigma_{\rm LT'}$~\cite{CLAS:2006ogr,CLAS:2008agj,Carman:2012qj}, Rosenbluth-separated $\sigma_{\rm L}$ and $\sigma_{\rm T}$~\cite{CLAS:2006ogr}, the ratio $\sigma_{\rm L}/\sigma_{\rm T}$ extracted from polarization transfer \cite{Raue:2004us,CLAS:2009sbn}, induced hyperon polarization $\mathcal{P}^0_{y'}$~\cite{CLAS:2014udv}, and beam--recoil transferred polarization~\cite{CLAS:2002zlc,CLAS:2009sbn}. In total CLAS provided roughly 5,700 cross section points for $\gamma_v p \to K^+Y$ versus only a few hundred points prior to CLAS. In addition, it provided $\sim$740 polarization observable points.

\begin{table}[!htb]
\caption{Summary of CLAS $KY$ electroproduction datasets from proton targets detailing the observables measured for $K^+\Lambda$ and $K^+\Sigma^0$ final states, the kinematic range, the number of kinematic bins, and the year of publication. See Ref.~\cite{Mart:2026tyg} for the complete list of references.}
\label{tab:electro}
\centering\small
\begin{tabular}{lccccc}
\toprule
Observables & $Q^2$ (GeV$^2$) & $W$ (GeV) & $\cos \theta_K^{\rm c.m.}$ & $N_{\rm bin}$ & Year \\
\midrule
\multicolumn{6}{l}{\em $\gamma_v p \to K^+\Lambda$} \\
$\sigma_{\rm U}$, $\sigma_{\rm LT}$, $\sigma_{\rm TT}$          & [0.65\,:\,2.55] & [1.65\,:\,2.35]  & [$-$0.8\,:\,1.0] & 318 & 2007 \\
$\sigma_{\rm L}$, $\sigma_{\rm T}$                            & 1.0             & [1.65\,:\,1.95]  & [$-$0.8\,:\,1.0] & 24  & 2007 \\
$\sigma_{\rm LT'}$                                    & 0.65, 1.00      & [1.60\,:\,2.10]  & [$-$0.8\,:\,1.0] & 96  & 2008 \\
$\sigma_{\rm U}$, $\sigma_{\rm LT}$, $\sigma_{\rm TT}$, $\sigma_{\rm LT'}$ & [1.80\,:\,3.45] & [1.63\,:\,2.575] & [$-$0.9\,:\,1.0] & 480 & 2013 \\
$\sigma_{\rm L}/\sigma_{\rm T}$                               & [0.3\,:\,1.5]   & [1.6\,:\,2.15]   & 1.0 & 3 & 2005 \\
                                                  & 1.5, 2.5        & [1.7\,:\,2.2]    & 1.0 & 6 & 2009 \\
$\mathcal{P}^0_{y'}$                              & 1.9             & [1.6\,:\,2.7]    & [$-$1.0\,:\,1.0] & 224 & 2014 \\
$\mathcal{P}'_x$, $\mathcal{P}'_z$, $\mathcal{P}'_{x'}$, $\mathcal{P}'_{z'}$ & [0.3\,:\,1.5]   & [1.6\,:\,2.15]   & [$-$1.0\,:\,1.0] & 38  & 2003 \\
$\mathcal{P}'_x$, $\mathcal{P}'_z$, $\mathcal{P}'_{x'}$, $\mathcal{P}'_{z'}$ & 2.5             & [1.75\,:\,2.31]  & [$-$0.8\,:\,0.9] & 76  & 2009 \\
\midrule
\multicolumn{6}{l}{\em $\gamma_v p \to K^+\Sigma^0$} \\
$\sigma_{\rm U}$, $\sigma_{\rm LT}$, $\sigma_{\rm TT}$          & [0.65\,:\,2.55] & [1.725\,:\,2.35] & [$-$0.8\,:\,1.0] & 240 & 2007 \\
$\sigma_{\rm L}$, $\sigma_{\rm T}$                            & 1.0             & [1.75\,:\,1.95]  & [$-$0.8\,:\,1.0] & 18  & 2007 \\
$\sigma_{\rm U}$, $\sigma_{\rm LT}$, $\sigma_{\rm TT}$, $\sigma_{\rm LT'}$ & [1.80\,:\,3.45] & [1.695\,:\,2.575] & [$-$0.9\,:\,1.0] & 450 & 2013 \\
$\mathcal{P}'_x$, $\mathcal{P}'_z$, $\mathcal{P}'_{x'}$, $\mathcal{P}'_{z'}$ & 2.5 & 2.1 & [$-$0.4\,:\,0.9] & 15 & 2009 \\
\bottomrule
\end{tabular}
\end{table}

\subsection{CLAS12 Electroproduction Data}

The CLAS spectrometer was decommissioned in 2012 and the large acceptance CLAS12 spectrometer was installed in its place in Hall~B~\cite{Burkert:2020akg}. This new spectrometer was optimized for electron beam operations up to 11~GeV, the maximum beam energy deliverable to Hall~B as part of the JLab 12-GeV upgrade project. CLAS12 is based on two superconducting magnets, a solenoid in the central region around the target and a toroid at forward angles. The CLAS12 torus magnet, like the original CLAS torus magnet, has a six-fold symmetry that divides the forward azimuthal acceptance in the polar angle range from 5$^\circ$ to 35$^\circ$ into six 60$^\circ$-wide sectors. A set of three multi-layer drift chambers in each sector and a forward vertex tracker are used for charged particle tracking to measure momenta and to define the event vertex. Downstream of the torus each sector is instrumented with a Cherenkov counter for hadron identification, scintillation counters for charged particle timing, and an electromagnetic calorimeter for electron and neutral particle identification. Just upstream of the first set of drift chambers is a gas Cherenkov counter for electron/pion discrimination and a forward tagging system to detect electrons and photons at polar angles from $2^\circ$ to $5^\circ$. The solenoid, which spans the angular range from 35$^\circ$ to 125$^\circ$, serves to focus the low-energy M{\o}ller background down the beampipe and to provide a magnetic field for charged particle momentum analysis in the central region. The detectors mounted within the solenoid include a neutron detector, a barrel of scintillation counters for charged particle timing measurements, and a silicon strip/micromegas tracking detector around the target. The detector system is designed to operate at beam-target luminosities of $\sim 1 \times 10^{35}$~cm$^{-2}$s$^{-1}$. The CLAS12 spectrometer provides for a broad kinematic coverage in $W$ up to 4~GeV, $Q^2$ from 0.05 to 12~GeV$^2$, and nearly complete c.m. angular coverage of the final state reaction phase space.

The CLAS12 $N^*$ program aims to measure exclusive electroproduction of the $\pi N$, $\eta N$, $\pi\pi N$, and $KY$ final states from an unpolarized proton target with a longitudinally polarized electron beam at beam energies up to 11~GeV, spanning $Q^2$ to 12~GeV$^2$, $W$ to 3.5~GeV, and the full c.m. angular range of the final state meson(s). The program is carried out within Run Group~A (RG-A, 10.2--10.6~GeV, collected in 2018--2019) and Run Group~K (RG-K), the latter dedicated to $KY$ electroproduction at lower beam energies to overlap with and extend the kinematic coverage of the measurements from the CLAS program. RG-A includes one approved experiment focusing on $KY$ electroproduction, E12-06-108A (Exclusive $N^* \to KY$ Studies with CLAS12)~\cite{e1206108a}. RG-K includes two approved experiments focusing on $KY$ electroproduction, E12-16-010A ($N^*$ Studies via $KY$ Electroproduction at 6.6 and 8.8~GeV)~\cite{e1216010a} and E12-16-010 (A Search for Hybrid Baryons in Hall~B with CLAS12)~\cite{e1216010}. RG-K collected data at 6.535 and 7.546~GeV in Fall 2018 and at 6.395 and 8.478~GeV in Spring 2024, amounting to roughly 50\% of the approved RG-K beam time. The remainder of the RG-K data collection will be scheduled within the next few years.

The physics goals of the CLAS12 $KY$ program are to: (i) confirm the signals of new baryon states seen in $\gamma p \to KY$ and extend the search for the remaining ``missing'' quark model states; (ii) explore the dynamical structure of the $N^*$ states from low to high $Q^2$, i.e., the evolution from meson--baryon cloud to quark-core degrees of freedom, including the search for predicted hybrid ($qqqg$) baryons; and (iii) provide insight into the emergence of hadron mass from QCD~\cite{Carman:2020qmb}. 

To date, two publications have come from analysis of the CLAS12 RG-K dataset from the Fall 2018 beam time. These include the first extensive data for beam-recoil polarization observables for the $K^+\Lambda$ and $K^+\Sigma^0$ final states ($Q^2$ [0.3\,:\,4.5]~GeV$^2$, W [1.6\,:\,2.4]~GeV, $\cos \theta_K^{\rm c.m.}$ [$-$1.0\,:\,1.0] including 1284 data points for each hyperon)~\cite{CLAS:2022yzd} and the first extensive dataset for recoil polarization observables for $K^+\Lambda$ and $K^+\Sigma^0$ (the first ever for the $K^+\Sigma^0$ final state) ($Q^2$ [0.3\,:\,4.5]~GeV$^2$, W [1.6\,:\,2.4]~GeV, $\cos \theta_K^{\rm c.m.}$ [$-$1.0\,:\,1.0] including 624 data points for each hyperon)~\cite{CLAS:2025vkn}. The maximum $Q^2$ limit of the 6.535~GeV data is 3.5~GeV$^2$ and that for the 7.546~GeV data is 4.5~GeV$^2$.

\section{\texorpdfstring{$N^*$}{N*} Spectrum and Structure from \texorpdfstring{$KY$}{KY} Final States}
\label{sec:motivation}

\subsection{Spectrum}

Constituent quark models~\cite{Loring:2001kx} and lattice QCD calculations~\cite{Dudek:2012ag} predict many more $N^*$ states than have been established from $\pi N$ scattering. Many of these ``missing'' resonances are predicted to have small couplings to $\pi N$ but appreciable couplings to $KY$. The existence of these predicted states is directly connected with the underlying degrees of freedom of the nucleon that govern hadronic production at moderate energies~\cite{Isgur:2000ad}. Spectroscopic studies of the nucleon resonance excitation spectrum are essential to gain a deeper understanding into strong interaction dynamics and QCD. This relevance comes not from a mere ``stamp collecting'' point of view. Rather, baryons are the most fundamental three-body systems in Nature. If we do not understand how QCD generates these bound states of three dressed quarks, then our understanding of Nature is incomplete.

Coupled-channel partial-wave analyses that include the CLAS $KY$ photoproduction data have established or provided strong evidence for a number of states in the mass range from 1.7 to 2.2~GeV~\cite{Nikonov:2007br,Anisovich:2011fc}, including the $N(1875)3/2^-$, $N(1880)1/2^+$, $N(1895)1/2^-$, $N(1900)3/2^+$, $N(2060)5/2^-$, $N(2100)1/2^+$, and $N(2120)3/2^-$, whose ratings were upgraded in recent editions of the Review of Particle Physics~\cite{PDG:2024}. These findings have shown that the hyperon polarization observables have had a decisive impact. 

It is important to appreciate that significant amounts of data in terms of cross sections and polarization observables for electroproduction of $K^+ \Lambda$ and $K^+ \Sigma^0$ spanning the full nucleon resonance region and beyond ($W$ up to 2.5~GeV) for $Q^2$ from 0.3 to 5.4~GeV$^2$ (bin limits) are now available (see Table~\ref{tab:electro}). These $KY$ data are also valuable as input to spectroscopic studies as they can be used to confirm the signals of new baryon states observed in photoproduction in a complementary fashion and may allow searches for higher-lying states that are not revealed in photoproduction. In this regard, lattice QCD calculations predict the existence of baryon states with glue as an active structural component~\cite{Dudek:2012ag}. Measurements of the extracted electrocouplings of such candidate states as a function of $Q^2$ is one approach to confirm the existence of such hybrid states as their amplitudes are expected to have a significantly different evolution with distance scale compared to three quark baryons with the same spin and parity~\cite{Li:1991yba}.

\subsection{Structure}

\begin{figure}[!htb]
\centering
\includegraphics[width=0.85\textwidth]{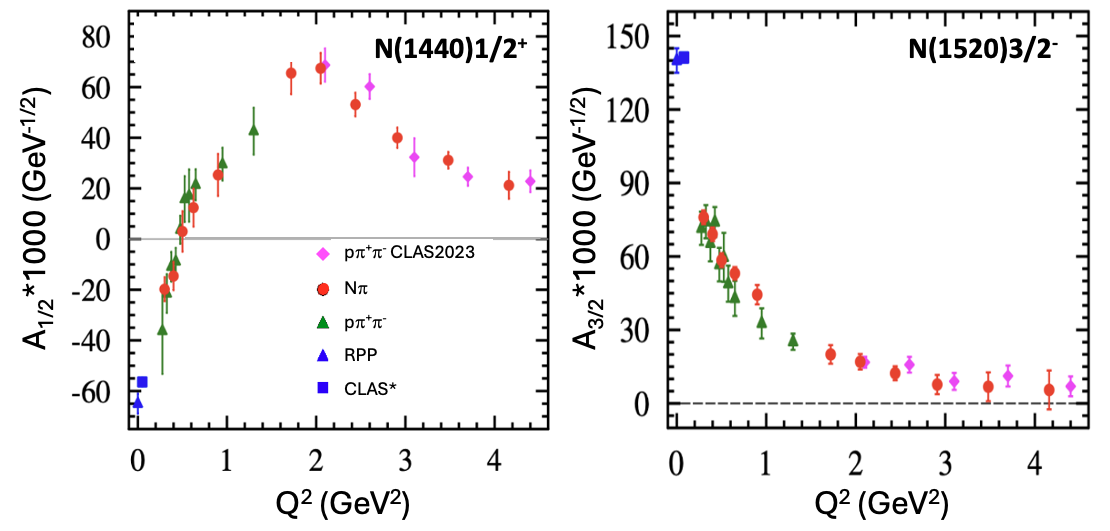}
\caption{$N(1440)1/2^+$ and $N(1520)3/2^-$ electrocouplings extracted from the $\pi N$~\cite{CLAS:2009ces} and $\pi^+\pi^-p$~\cite{Mokeev:2015lda,CLAS:2012wxw, Mokeev:2023zhq} electroproduction channels. The photocouplings from the Review of Particle Physics~\cite{PDG:2024} and from Ref.~\cite{CLAS:2009tyz} are shown by the blue squares and triangles, respectively. The key to the symbols and the color coding is shown in the left panel.}
\label{fig:ecoup}
\end{figure}

The electroexcitation amplitudes, also known as the $\gamma_v p N^*$ electrocouplings, include the transverse helicity amplitudes $A_{1/2}(Q^2)$ and $A_{3/2}(Q^2)$ and the longitudinal amplitude $S_{1/2}(Q^2)$. They are extracted from fits to measured cross sections and polarization observables within reaction models that account for both the resonant and non-resonant contributions~\cite{Aznauryan:2011qj,Carman:2020qmb}. CLAS data have provided the electrocouplings for most $N^*$ states up to 1.8~GeV from the $\pi N$ and $\pi^+\pi^-p$ channels for $Q^2 < 5$~GeV$^2$. As shown for two examples in Fig.~\ref{fig:ecoup}, the independent extractions from these two channels, which have very different non-resonant mechanisms, agree well, providing compelling evidence for the reliability of the results~\cite{Carman:2023zke,Mokeev:2023zhq,Achenbach:2025kfx,Mokeev:2025hhe}. The comparison with quark-models~\cite{Aznauryan:2012ec,Obukhovsky:2013fpa,Santopinto:2012nq} and continuum Schwinger function method~\cite{Carman:2023zke,Achenbach:2025kfx} predictions reveals that at low $Q^2$ ($\lesssim 1$~GeV$^2$) the meson--baryon cloud contributes substantially, while at higher $Q^2$ the quark core increasingly dominates, with the relative importance of the two depending on the quantum numbers of the state. Extending these studies to $Q^2 > 5$~GeV$^2$, where the transition toward perturbative dynamics is expected, is one of the principal goals of the CLAS12 program.

For the higher-lying states with $W > 1.6$~GeV, which may couple only weakly to $\pi N$, data from the $KY$ channels are critical, both to provide an independent extraction of the electrocouplings and to cross-check the results from $\pi\pi N$ studies. This requires a reaction model that describes the $KY$ data in the resonance region. Several single-channel approaches have been developed, including isobar models (e.g., Kaon-MAID~\cite{Mart:1999ed}, the models of Mart~\cite{Mart:2026tyg,Djaja:2025hzz}, Byd{\v{z}}ovsk{\'y} and Skoupil~\cite{Skoupil:2018vdh}), and the Regge-plus-resonance (RPR) framework \cite{Corthals:2005ce,Cruz:2012bv,Bydzovsky:2019hgn}). Multi-channel approaches include the Bonn--Gatchina~\cite{Anisovich:2011fc}, J\"ulich--Bonn \cite{Ronchen:2012eg}, GWU/SAID~\cite{Briscoe:2023gmb}, and Argonne--Osaka~\cite{Kamano:2013iva,Kamano:2016bgm} frameworks; see Refs.~\cite{Mart:2026tyg,Carman:2020qmb} for further details. However, no single-channel model has yet been shown to adequately describe the $KY$ electroproduction data in the resonance region, and the coupled-channel frameworks have so far been constrained almost entirely by photoproduction data. A further difficulty is that the electroproduction database is far sparser in $(Q^2, W, \cos \theta_K^{\rm c.m.})$ than for photoproduction or for the $\pi N$ channels.

There has, however, been encouraging recent progress. The J\"ulich--Bonn--Washington (JBW) group has, for the first time, included $K^+\Lambda$ electroproduction data in a coupled-channel analysis~\cite{Mai:2023cbp}, and has performed a global data-driven determination of baryon transition form factors from the $\pi N$, $\eta N$, and $K\Lambda$ electroproduction data~\cite{Wang:2024byt}. This approach represents an extension of the original J\"ulich-Bonn coupled-channel model developed for photoproduction~\cite{Ronchen:2012eg}. New covariant isobar models for $K^+\Lambda$ electroproduction fit to nearly 2\,000 data points have also recently appeared~\cite{Djaja:2025hzz}. These efforts demonstrate the path toward an extraction of $N^*$ electrocouplings from the $KY$ channels, and they underscore the need for new precision data for both cross sections and polarization observables with fine multi-dimensional binning over a broad kinematic range.

\section{Recent Results}
\label{sec:results}

\subsection{CLAS Beam--Recoil Transferred Polarization in \texorpdfstring{$\gamma p \to K^+\Lambda$}{gamma p --> K+ Lambda}}
\label{sec:cxcz}

\begin{figure}[!htb]
\centering
\includegraphics[width=0.85\textwidth]{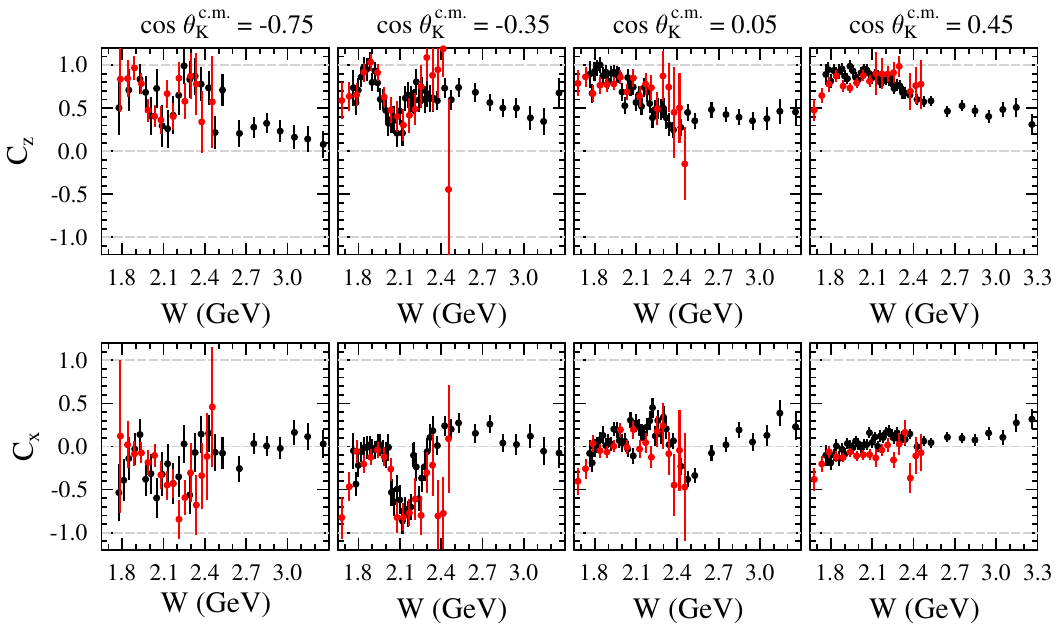}
\caption{Beam--recoil transferred polarization $C_z$ (top) and $C_x$ (bottom) for $\vec\gamma p \to K^+\vec\Lambda$ vs. $W$ for representative bins in $\cos \theta_K^{\rm c.m.}$ from the CLAS g12 dataset (black)~\cite{CLAS:2025azh} compared to the earlier CLAS g1c results (red)~\cite{CLAS:2006pde}.}
\label{fig:cxcz}
\end{figure}

\begin{figure*}[htbp]
\centering
\includegraphics[width=1.0\textwidth]{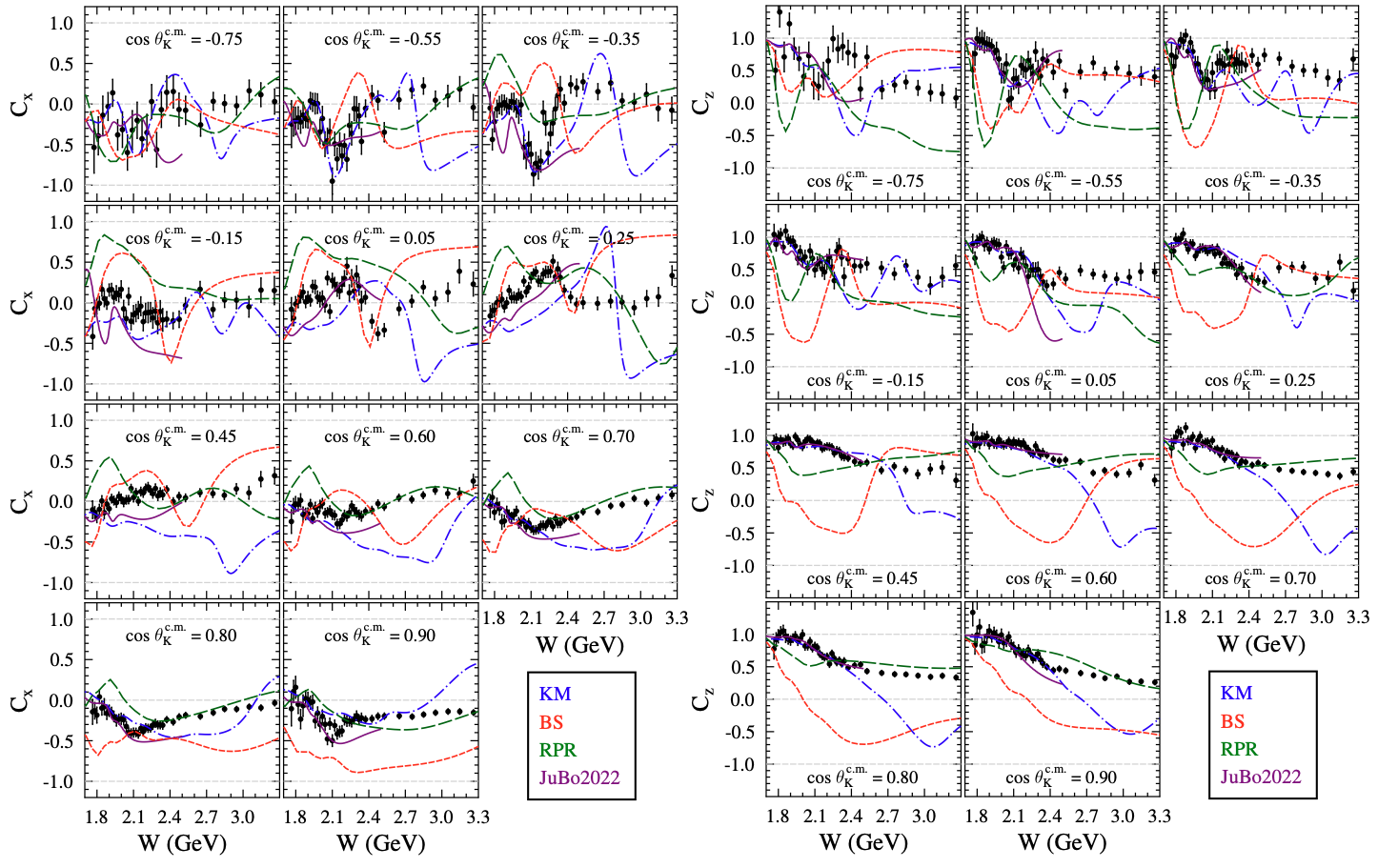}
\caption{Results for $C_x$ (left) and $C_z$ (right) as a function of $W$ for different $\cos\theta_K^{\rm c.m.}$ bins as indicated~\cite{CLAS:2025azh}. The curves are calculations from the isobar models of Kaon-Maid (KM)~\cite{Clymton:2021wof,Luthfiyah:2021yqe} (blue dot-dashed) and Byd{\v{z}}ovsk{\'y} and Skoupil (BS)~\cite{Skoupil:2018vdh} (red short dash), as well as the RPR model from Byd{\v{z}}ovsk{\'y} and Skoupil \cite{Bydzovsky:2019hgn} (green long dash). The coupled-channels solution from the JuBo2022 model~\cite{Ronchen:2022hqk} available up to $W_{\rm max} = 2.5$~GeV is shown by the purple solid curves.}
\label{fig:CxCzvsw}
\end{figure*}

The first measurements of the beam--recoil transferred polarization observables $C_x$ and $C_z$ for $\vec\gamma p \to K^+\vec\Lambda$ and $K^+\vec\Sigma^0$ were published in 2007 based on the CLAS g1c dataset~\cite{CLAS:2006pde}. These observables characterize the polarization transfer from a circularly polarized incident photon beam to a recoiling hyperon along orthogonal axes in the hadron reaction plane. These data have had a significant impact on the coupled-channel analyses that led to the evidence for new $N^*$ states~\cite{Nikonov:2007br,Burkert:2025coj}. A new measurement based on the higher-statistics CLAS g12 dataset has now been published~\cite{CLAS:2025azh}. It extends the kinematic coverage up to $W=3.33$~GeV from the previous limit of $W=2.5$~GeV with significantly improved statistical precision in the region of overlap ($1.78 < W < 2.5$~GeV). A total of 410 kinematic bins over $-0.85 < \cos \theta_K^{\rm c.m.} < 0.95$ have been provided based on an analysis that employs a simultaneous maximum-likelihood extraction of $C_x$ and $C_z$ using event-by-event background weights. As shown in Fig.~\ref{fig:cxcz}, the new data are in good agreement with the earlier g1c results in the region of overlap but have much reduced statistical uncertainties. Figure~\ref{fig:CxCzvsw} compares the new $C_x$ and $C_z$ data to the Kaon-MAID~\cite{Clymton:2021wof,Luthfiyah:2021yqe}, Byd{\v{z}}ovsk{\'y} and Skoupil~\cite{Skoupil:2018vdh}, RPR~\cite{Bydzovsky:2019hgn}, and J\"ulich--Bonn~\cite{Ronchen:2022hqk} models. None of the models describes the data over the full kinematic range, with large differences among the calculations apparent, especially at backward angles and at the highest $W$, where the data are now the first to constrain the $t$- and $u$-channel processes that dominate at high energies but extend into the resonance region. Fits of these new data within the available models are underway to assess their impact on the $N^*$ spectrum and properties.

\subsection{CLAS12 Beam--Recoil Transferred Polarization in \texorpdfstring{$\gamma_v p \to K^+Y$}{gammav p --> K+ Y}}
\label{sec:pxpz}

\begin{figure}[!htb]
\centering
\includegraphics[width=0.8\textwidth]{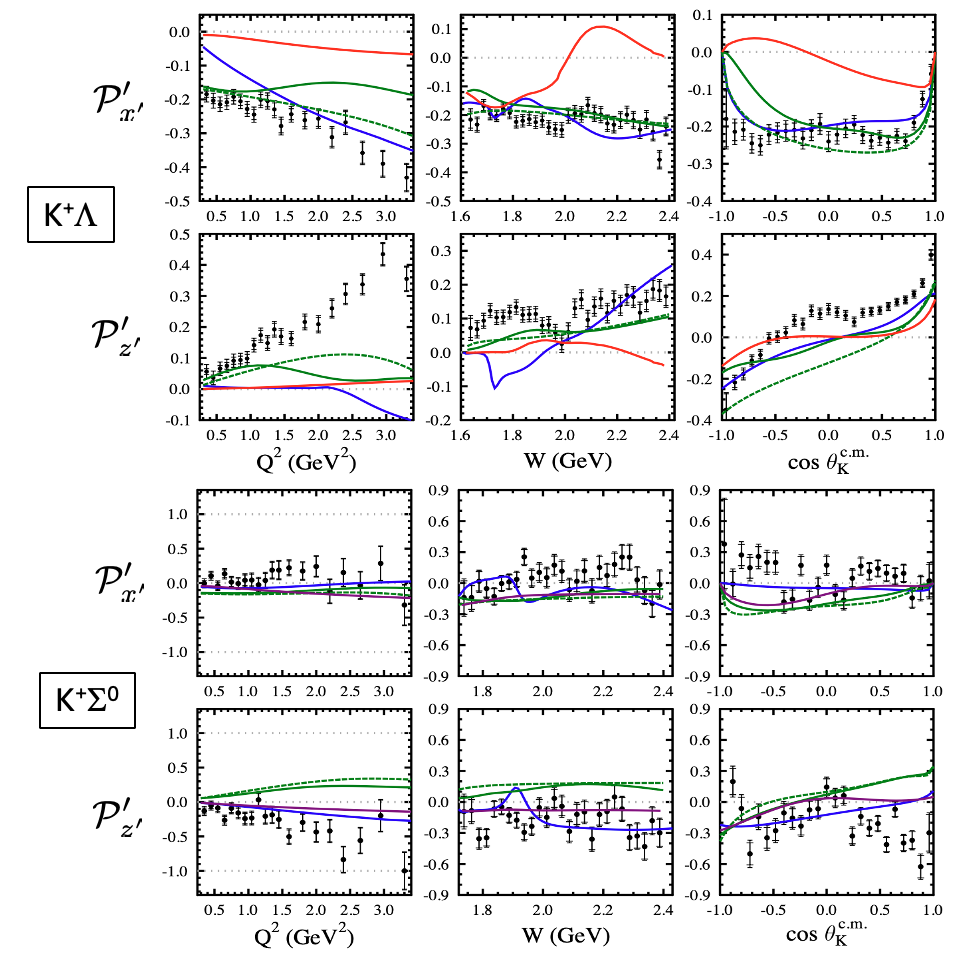}
\caption{CLAS12 beam--recoil transferred polarization $\mathcal{P}'_{x'}$ and $\mathcal{P}'_{z'}$ for $K^+\Lambda$ (top) and $K^+\Sigma^0$ (bottom) vs. $Q^2$, $W$, and $\cos \theta_K^{\rm c.m.}$, integrated over the other kinematic variables, from the RG-K Fall 2018 data at 6.535~GeV~\cite{CLAS:2022yzd}. The curves are calculations from RPR~\cite{Corthals:2007kc,Cruz:2012bv} (solid green - full RPR-2011 model, dashed green - RPR-2011 model with resonance terms off), Byd{\v{z}}ovsk{\'y} and Skoupil~\cite{Skoupil:2018vdh} (red), Kaon-MAID~\cite{Mart:1999ed,Mart:2000jv} (blue), and Saclay-Lyon~\cite{David:1995pi} (purple).}
\label{fig:ptrans}
\end{figure}

The first CLAS12 $KY$ electroproduction measurements were based on the RG-K Fall 2018 data at 6.535~GeV (accumulated charge $\sim$26~mC) and 7.546~GeV (accumulated charge $\sim$19~mC). These data represent only about 10\% of the full approved beam time, but already provide roughly five times the statistics of the existing CLAS data. The beam--recoil transferred polarization components $\mathcal{P}'_{x}$, $\mathcal{P}'_{z}$ (axes defined with respect to the virtual photon direction) and $\mathcal{P}'_{x'}$, $\mathcal{P}'_{z'}$ (axes defined with respect to the kaon direction) were measured for both $K^+\Lambda$ and $K^+\Sigma^0$ over $0.3 < Q^2 < 4.5$~GeV$^2$, $1.6 < W < 2.4$~GeV, and the full range of $\cos \theta_K^{\rm c.m.}$~\cite{CLAS:2022yzd}. The results were analyzed as a function of $Q^2$, $W$, and $\cos \theta_K^{\rm c.m.}$ in a one-fold differential manner, i.e., integrated over two of the three kinematic variables and over $\Phi$. These results are shown in Fig.~\ref{fig:ptrans} along with predictions from several single-channel models. 

These new CLAS12 data have been compared to predictions from several available single-channel models that have varying sensitivities to the $s$-channel resonance contributions. The different models mainly account for the sign of the hyperon polarization and qualitatively reproduce at least some of the kinematic trends vs.~$Q^2$, $W$, and $\cos \theta_K^{\rm c.m.}$. However, a detailed comparison shows that these new data from CLAS12 will allow for improved constraints on any reaction model. It is also important to consider that reaction models whose development is based only on the fits to the available $\gamma p \to K^+Y$ photoproduction data are not able to reproduce the electroproduction data. A proper reaction model will necessarily require a simultaneous fit to both $K^+Y$ photo- and electroproduction data over the broad kinematic range of the available data. Analyses of the CLAS12 data within a broad $Q^2$ range will allow us to establish the additional mechanisms contributing to $KY$ electroproduction that cannot be seen in photoproduction. These new mechanisms can be related either with the longitudinal electroproduction amplitudes or emerge gradually as $Q^2$ increases. Accounting for all mechanisms seen in the experimental data is critical for the extraction of the $\gamma_v pN^*$ electrocouplings. The development of such a model, as well as inclusion of these data with a coupled-channels approach, will also allow for studies of which $N^*$ states couple to $KY$ to extend the investigations of these beam-recoil polarization observables that were so important in photoproduction (see Section~\ref{sec:cxcz}).

However, these data will remain a challenge to describe within reaction models given their integrated presentation. The next step in the analysis of these observables will be to employ the full approved RG-K dataset to extract these quantities, finely binned in a multi-dimensional analysis in $Q^2$, $W$, and $\cos \theta_K^{\rm c.m.}$. That analysis is now getting underway based on a new dataset for RG-K collected in 2024 (see details on this new dataset in Section~\ref{sec:rgk}).

\subsection{L/T Ratio from Polarization Transfer in Electroproduction}

The $\Lambda$ polarization transfer data can be used to extract the ratio of the longitudinal-to-transverse structure functions $R_\sigma = \sigma_{\rm L}/\sigma_{\rm T}$ at $\cos \theta_K^{\rm c.m.} =1$. This ratio has been previously measured at $\cos \theta_K^{\rm c.m.} = 1$~\cite{Bebek:1977bv,E93018:2002cpu} and for $\cos \theta_K^{\rm c.m.} \ne 1$~\cite{CLAS:2006ogr} using the Rosenbluth separation technique. Previously published polarization transfer results from CLAS~\cite{Raue:2004us,CLAS:2009sbn} at beam energies up to 6~GeV were used to extract $R_\sigma$ at $\cos \theta_K^{\rm c.m.} = 1$ for a limited number of points in bins of $Q^2$ and $W$.

\begin{figure}[!htb]
\centering
\includegraphics[width=0.95\textwidth]{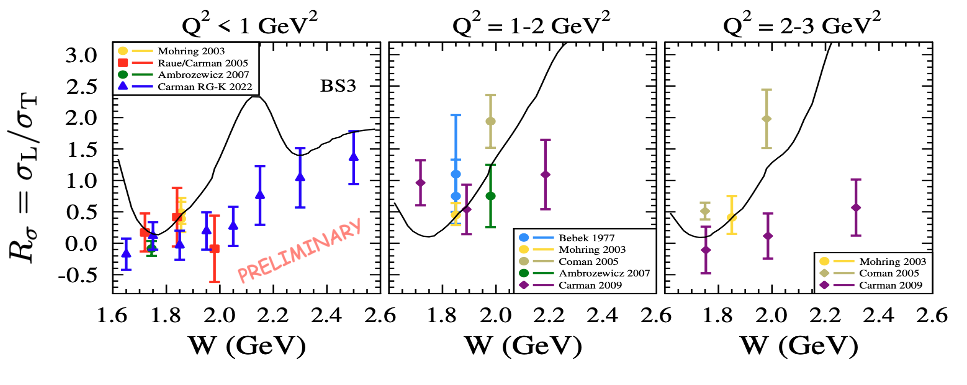}
\caption{Preliminary CLAS12 results (blue triangles) for $R_\sigma = \sigma_{\rm L}/\sigma_{\rm T}$ at $\cos \theta_K^{\rm c.m.} = 1$ and $Q^2 < 1$~GeV$^2$ for $K^+\Lambda$ vs. $W$ compared with other measurements that extend up to $\sim$3~GeV$^2$~\cite{Raue:2004us,CLAS:2006ogr,CLAS:2009sbn}. The overlaid curve is from the isobar model of Byd{\v{z}}ovsk{\'y} and Skoupil~\cite{Skoupil:2018vdh}. The analysis was carried out by J.~Landwersiek~\cite{jland}.}
\label{fig:RLT}
\end{figure}

At parallel or anti-parallel kinematics ($\cos \theta_K^{\rm c.m.} = \pm 1$), the transferred polarization can be used to measure the ratio $R_\sigma$ without a Rosenbluth separation. At $\cos \theta_K^{\rm c.m.} = 1$, the ratio $R_\sigma$ is given by~\cite{Raue:2004us,CLAS:2009sbn}
\begin{equation}
\label{rlt}
R_\sigma = \frac{\sigma_{\rm L}}{\sigma_{\rm T}} = \frac{1}{\epsilon}\left(\frac{\sqrt{1-\epsilon^2}}{\mathcal{P}'_{z,z'}} - 1\right).
\end{equation}
To make maximal use of the data, both the $z$ and $z'$ components are combined in the quantity $R_{\rm sum} = (\mathcal{P}'_z + \mathcal{P}'_{z'})\,\sigma_{\rm U}/\sqrt{1-\epsilon^2}$, which is fit as a function of $\cos \theta_K^{\rm c.m.}$ with a third-order polynomial. From the extrapolated value at $\cos \theta_K^{\rm c.m.} = 1$, $R_{\rm sum}$ can then be inverted to determine ${\cal P}'_z$ (or equivalently ${\cal P}'_{z'}$), which in turn is used to extract $R_\sigma$ using Eq.~\ref{rlt}. Preliminary results for $K^+\Lambda$ from the CLAS12 RG-K Fall 2018 data are shown in Fig.~\ref{fig:RLT}. The new data significantly extend the range in $W$ of the existing measurements for $Q^2 < 1$~GeV$^2$. 

In general, the ratio $R_\sigma$ provides stringent tests of the dominance of the $t$-channel kaon pole and the kaon form factor, of the onset of QCD factorization and handbag dynamics, and of the relative strength of the transverse and longitudinal $N^*$ electrocouplings. For the studies at $\cos \theta_K^{\rm c.m.} = 1$, the isobar model of Byd{\v{z}}ovsk{\'y} and Skoupil~\cite{Skoupil:2018vdh} predicts a strong rise of $R_\sigma$ near $W\approx 2.1$~GeV at low $Q^2$ that is not seen in the data. The JBW coupled-channel analysis~\cite{Mai:2023cbp} has compared its calculations with the existing $R_\sigma$ data from CLAS at the parallel kinematic points. However, given the broad $Q^2$ and $W$ bins of these data, the origin of the clear disagreements with the data is difficult to pursue. The RG-K Spring 2024 data will enable $R_\sigma$ to be extracted in fine bins in $Q^2$, $W$, and $\cos \theta_K^{\rm c.m.}$, providing much more detailed feedback to the models.

\subsection{CLAS12 Recoil Hyperon Polarization in \texorpdfstring{$\gamma_v p \to K^+Y$}{gammav p --> Y}}

\begin{figure}[!htb]
\centering
\includegraphics[width=0.85\textwidth]{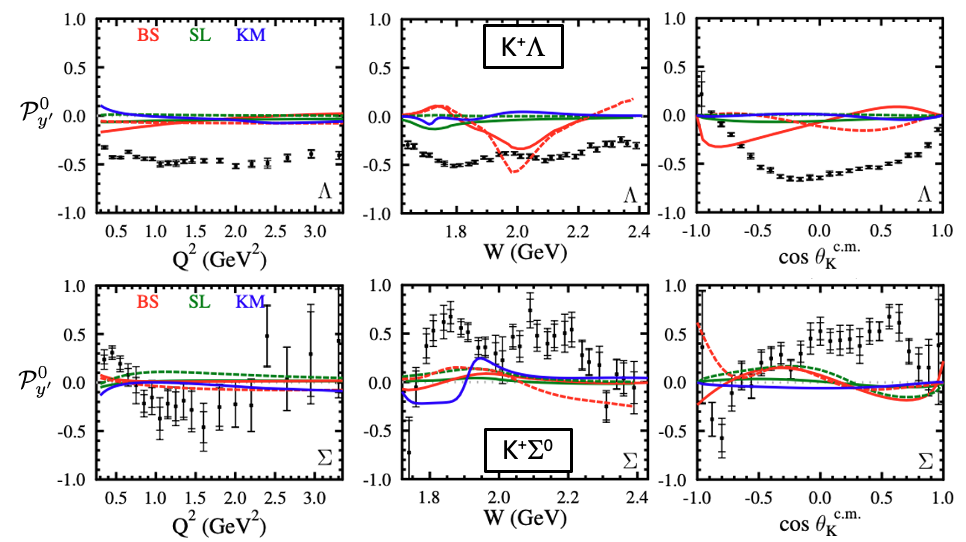}
\caption{CLAS12 recoil polarization $\mathcal{P}^0_{y'}$ for $K^+\Lambda$ (top) and $K^+\Sigma^0$ (bottom) vs. $Q^2$ (left), $W$ (middle), and $\cos \theta_K^{\rm c.m.}$ (right), summed over $0.3 < Q^2 < 3.5$~GeV$^2$, from the RG-K Fall 2018 data at 6.535~GeV~\cite{CLAS:2025vkn}. The curves are calculations from the isobar models of Saclay-Lyon (SL)~\cite{David:1995pi,Mizutani:1997sd} (green), Kaon-MAID (KM)~\cite{Mart:1999ed,Mart:2000jv} (blue), and Byd{\v{z}}ovsk{\'y} and Skoupil~\cite{Skoupil:2018vdh,Petrellis:2024ybj} (red). The dashed curves are from the corresponding models with the non-resonant terms turned off. }
\label{fig:precoil}
\end{figure}

The recoil hyperon polarization for $K^+\Lambda$ and $K^+\Sigma^0$ has been measured from the RG-K Fall 2018 data over the same kinematic range as the beam-recoil polarization transfer data discussed in Section~\ref{sec:pxpz}~\cite{CLAS:2025vkn}. Figure~\ref{fig:precoil} shows the CLAS12 data for ${\cal P}^0_{y'}$. The ${\cal P}^0$ data for the $\Lambda$ hyperon vary rather smoothly vs. $Q^2$, $W$, and $\cos \theta_K^{\rm c.m.}$. The most notable feature is in the $W$ dependence of ${\cal P}^0_{y'}$ where statistically meaningful dips are seen at $W \approx 1.8$~GeV and $\approx 2.1$~GeV. The polarization has a slow and rather smooth variation vs. $Q^2$ with $\langle {\cal P}^0 \rangle \sim -0.5$. The data are consistent with the earlier CLAS results at 5.479~GeV~\cite{CLAS:2014udv} and extend them to lower $Q^2$ with much improved statistical precision. The data for ${\cal P}^0_\Sigma$, measured for the first time ever in this RG-K dataset, have larger statistical uncertainties compared to ${\cal P}^0_\Lambda$ due to dilution effects in the $\Sigma^0 \to \Lambda \gamma$ decay. The ${\cal P}^0_\Sigma$ components vary smoothly from $-0.5$ at back angles to 0.5 at forward angles. The dependence on $Q^2$ and $W$ displays a stronger kinematic dependence compared to ${\cal P}^0_\Lambda$. 

The data are compared with several single-channel models whose predictions differ strongly from the data and from each other. Calculations of the $K^+\Lambda$ polarization observables from the JBW coupled-channel model~\cite{Mai:2023cbp}, which describes the $K^+\Lambda$ photoproduction data well, show a clear mismatch with the data. The new electroproduction polarization data are therefore expected to constrain primarily the longitudinal multipoles. However, the highly integrated nature of the published CLAS12 data makes direct inclusion in such fits difficult. This emphasizes that multi-dimensional analyses in fine bins of $Q^2$, $W$, and $\cos \theta_K^{\rm c.m.}$ are required for these observables to have an essential impact; such analyses are now possible with the Spring 2024 RG-K data, which provide an additional factor of $\sim$5 in accumulated charge.

It is important to note that many resonances in the mass range of $W > 1.8$~GeV have total decay widths exceeding 250-300~MeV. As a result, their presence may not manifest as distinct peaks in the $W$-dependence of the observables. However, their contributions can still be identified in future combined analyses that include the $KY$ differential cross sections and polarization observables. In fact, only by accounting for these data will the reaction models provide detailed information on the reaction mechanism and the contributing $N^*$ states in the $W$ range above 1.6~GeV.

\section{CLAS12 Ongoing Analysis}
\label{sec:rgk}

\begin{figure}[!htb]
\centering
\includegraphics[width=0.8\textwidth]{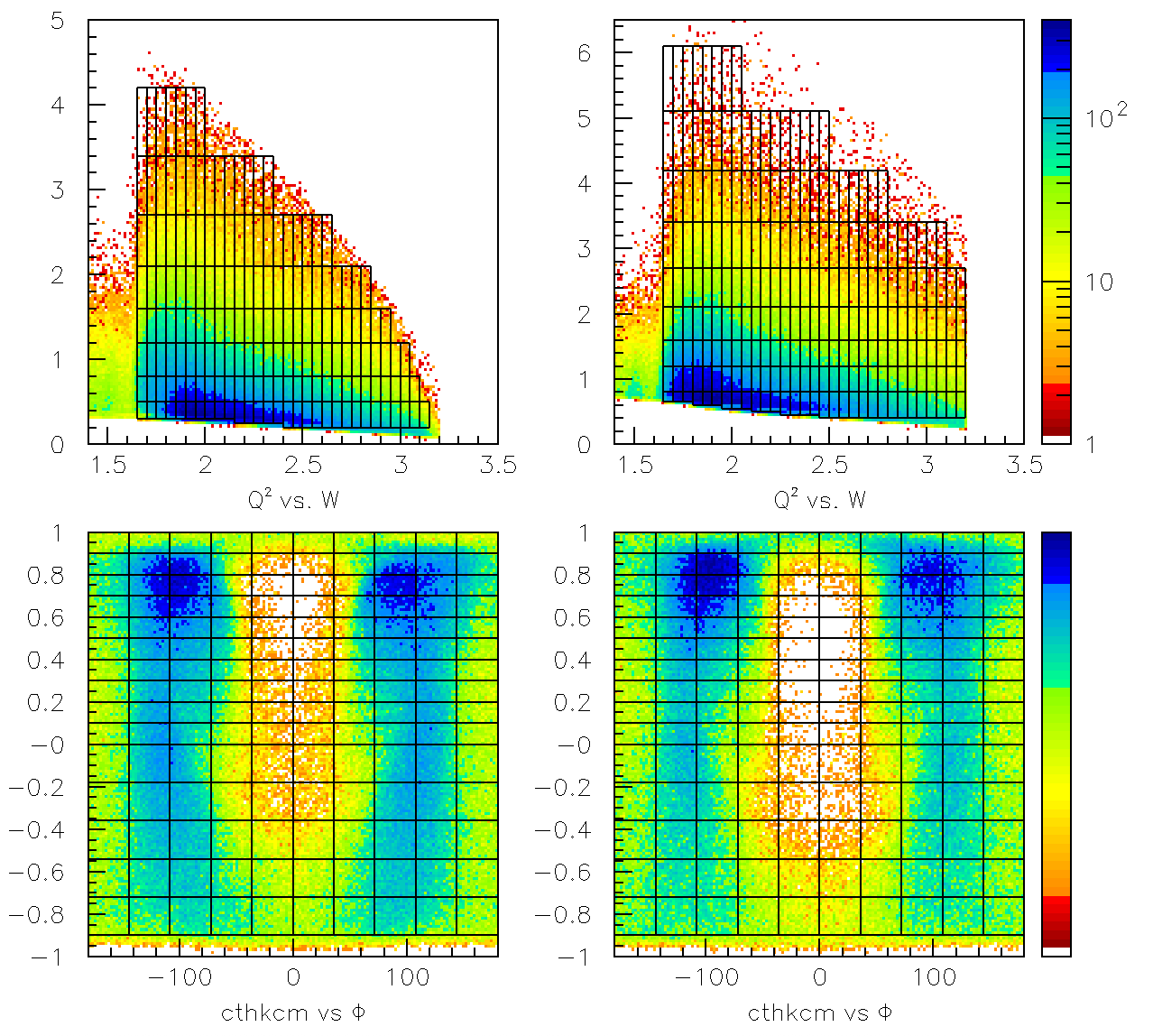}
\caption{Kinematic coverage of the RG-K Spring 2024 $K^+Y$ data at 6.395~GeV (left) and 8.478~GeV (right): $Q^2$ vs. $W$ (top) and $\cos \theta_K^{\rm c.m.}$ vs. $\Phi$ (bottom), with the analysis binning overlaid.}
\label{fig:rgkkin}
\end{figure}

The RG-K Spring 2024 run collected data at beam energies of 6.395~GeV (accumulated charge $\sim$91~mC) and 8.478~GeV (accumulated charge $\sim$82~mC) at a luminosity of $\sim 1 \times 10^{35}$~cm$^{-2}$s$^{-1}$, an order of magnitude higher than for the CLAS datasets noted in Table~\ref{tab:electro}. Calibration and data processing of these datasets are complete and the physics analysis is underway. Table~\ref{tab:datasets} compares the CLAS dataset (called e1f) used for the most recent CLAS separated structure function measurement~\cite{Carman:2012qj} with the RG-K Spring 2024 datasets. The new data extend the coverage to lower $Q^2$ and to higher $W$, with yields that are larger by a factor of 30--50 for both hyperons, allowing for much finer binning in all four kinematic variables (see Fig.~\ref{fig:rgkkin}).

\begin{table}[!htb]
\caption{Comparison of the CLAS e1f dataset~\cite{Carman:2012qj} with the CLAS12 RG-K Spring 2024 datasets for $KY$ electroproduction. $N_{\rm bins}$ gives the number of bins in $Q^2$/$W$/$\cos \theta_K^{\rm c.m.}$/$\Phi$, and $N_\Lambda$/$N_\Sigma$ the approximate hyperon yields.}
\label{tab:datasets}
\centering\small
\begin{tabular}{lccc}
\toprule
Quantity & e1f (CLAS) & \multicolumn{2}{c}{RG-K (CLAS12)} \\
\midrule
$E_{\rm beam}$ (GeV)            & 5.479          & 6.395           & 8.478 \\
$Q^2$ (GeV$^2$)                 & [1.4\,:\,3.9] & [0.2\,:\,4.2] & [0.4\,:\,6.1] \\
$W$ (GeV)                       & [1.6\,:\,2.6] & [1.6\,:\,3.2] & [1.6\,:\,3.4] \\
$\cos \theta_K^{\rm c.m.}$                          & [$-$1\,:\,1]  & [$-$1\,:\,1]  & [$-$1\,:\,1] \\
$\Phi$                          & [$-180^\circ$\,:\,$180^\circ$] & [$-180^\circ$\,:\,$180^\circ$] & [$-180^\circ$\,:\,$180^\circ$] \\
$\mathcal{L}$ (cm$^{-2}$s$^{-1}$) & $10^{34}$  & $10^{35}$     & $10^{35}$ \\
$Q_{\rm tot}$ (mC)              & 16           & 91            & 82 \\
$N_{\rm bins}$                  & 3/20/10/8    & 8/30/15/10    & 9/35/15/10 \\
$N_\Lambda$ / $N_\Sigma$        & $3.6\times10^5$ / $1.6\times10^5$ & $1.6\times10^7$ / $6.1\times10^6$ & $1.0\times10^7$ / $3.4\times10^6$ \\
\bottomrule
\end{tabular}
\end{table}

\begin{figure}[!htb]
\centering
\includegraphics[width=\textwidth]{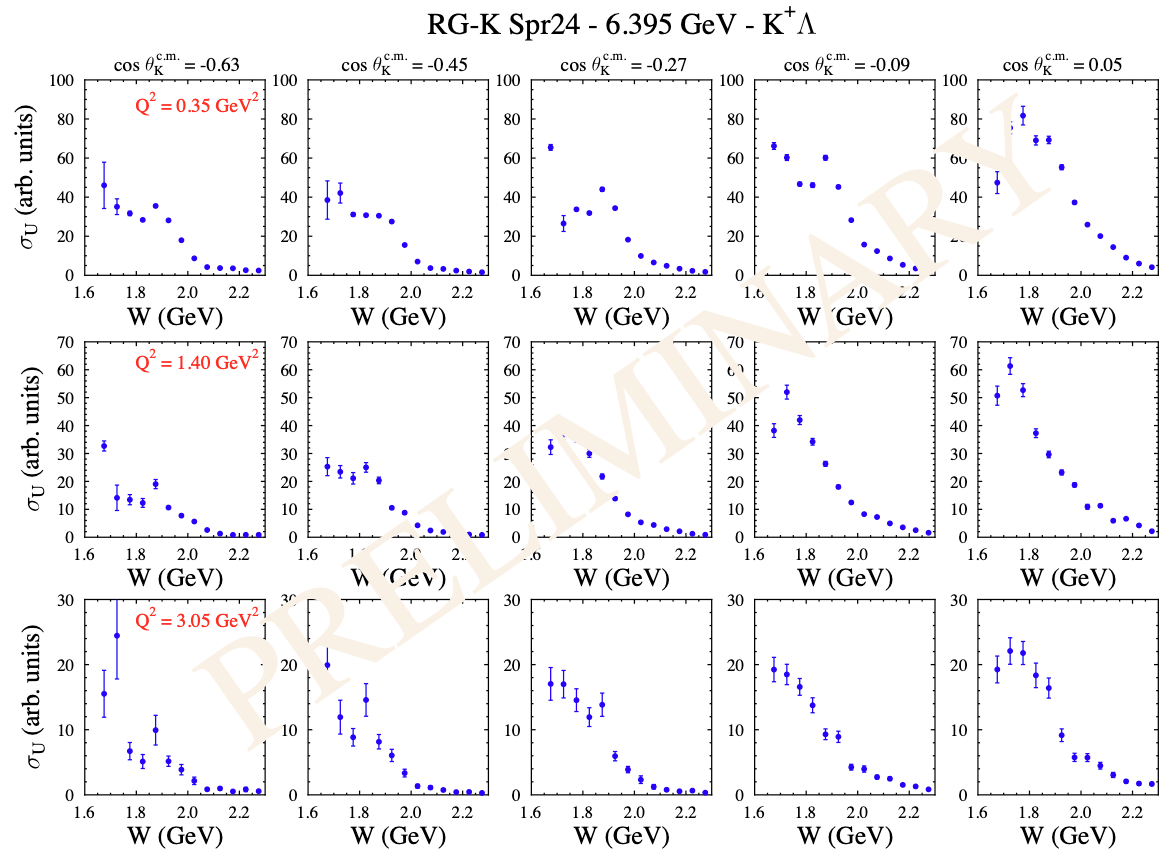}
\caption{Preliminary structure function $\sigma_{\rm U}$ (arbitrary units) for $K^+\Lambda$ vs. $W$ for representative bins in $\cos \theta_K^{\rm c.m.}$ at $Q^2 = 0.35$, 1.40, and 3.05~GeV$^2$ from the CLAS12 RG-K Spring 2024 data at 6.395~GeV.}
\label{fig:sigu3plam}
\end{figure}

\begin{figure}[!htb]
\centering
\includegraphics[width=\textwidth]{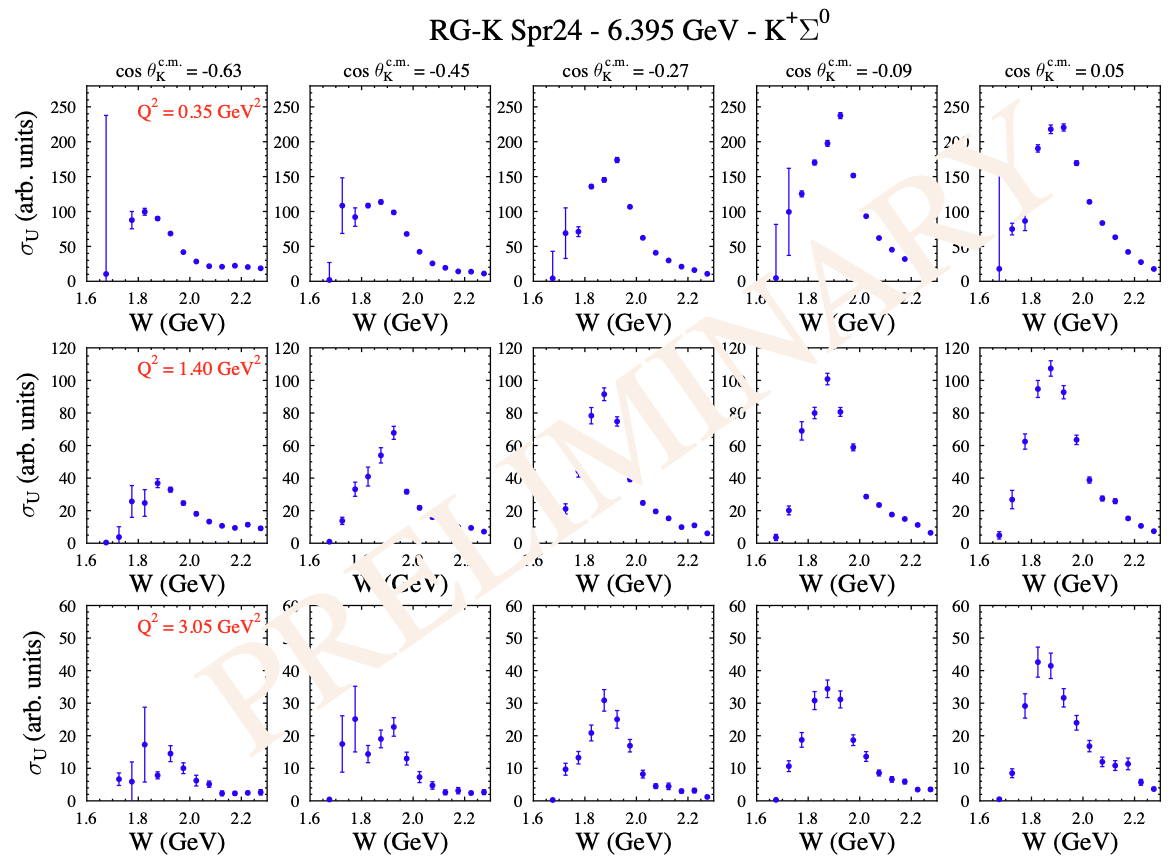}
\caption{Preliminary structure function $\sigma_{\rm U}$ (arbitrary units) for $K^+\Sigma^0$ vs. $W$ for representative bins in $\cos \theta_K^{\rm c.m.}$ at $Q^2 = 0.35$, 1.40, and 3.05~GeV$^2$ from the CLAS12 RG-K Spring 2024 data at 6.395~GeV.}
\label{fig:sigu3psig}
\end{figure}

The analysis of the CLAS12 RG-K Spring 2024 data toward the separated structure functions $\sigma_{\rm U}$, $\sigma_{\rm LT}$, $\sigma_{\rm TT}$, and $\sigma_{\rm LT'}$ of Eq.~(\ref{eq:xsec}) is advancing. Figures~\ref{fig:sigu3plam} and \ref{fig:sigu3psig} show representative preliminary results from the 6.395~GeV dataset for $\sigma_{\rm U}$ for $K^+\Lambda$ and $K^+\Sigma^0$ vs. $W$ in several bins of $\cos \theta_K^{\rm c.m.}$ and $Q^2$, shown in arbitrary units. Clear structures are already visible in $W$, which reflect contributions from $N^* \to KY$ decays, interference effects, and final-state interactions; the distinct behaviors of the $K^+\Lambda$ and $K^+\Sigma^0$ final states reflect the isospin filter provided by the hyperon, as only $I=1/2$ $N^*$ states couple to $K^+\Lambda$, while both $N^*$ and $\Delta^*$ states couple to $K^+\Sigma^0$. Work is ongoing on the background subtraction, acceptance and radiative corrections, and systematic studies, together with momentum corrections and fiducial cuts. In parallel, analyses of the transferred and induced hyperon polarization in fine multi-dimensional bins are getting underway.

\section{Future Prospects}
\label{sec:future}

The remaining RG-K beam time, to be scheduled within the next few years, will double the collected charge and, together with the RG-A data at 10.6~GeV, extend the CLAS12 $KY$ electroproduction data to $Q^2 \approx 10$--12~GeV$^2$. These data along with those already available from the CLAS program will form the basis to extract the $\gamma_v p N^*$ electrocouplings of the higher-lying $N^*$ states from the $KY$ channels, which will require the continued development of both single-channel $KY$ and coupled-channel reaction models capable of describing both the photo- and electroproduction observables.

A further goal of the RG-K program is the search for hybrid baryons. Lattice QCD calculations predict hybrid baryon states, with the lightest $J^P = 1/2^+$ and $3/2^+$ states expected in the mass range 2.2--2.8~GeV~\cite{Dudek:2012ag}. Since hybrid states have the same quantum numbers as ordinary three-quark states, their identification relies on the $Q^2$ evolution of their electrocouplings. Owing to the extra glue component in their valence structure, $A_{1/2}(Q^2)$ and $A_{3/2}(Q^2)$ are expected to fall off faster than those of ordinary $q^3$ states, and $S_{1/2}(Q^2)$ is expected to be strongly suppressed relative to $A_{1/2}(Q^2)$~\cite{Li:1991yba}. The $KY$ and $\pi\pi N$ final states, with their sensitivity to high-mass states, are the channels of choice for this search. Advanced quark-model predictions of the electrocouplings of hybrid baryons are needed for their identification.

\section{Summary and Concluding Remarks}
\label{sec:conclusions}

The study of $N^*$ states is one of the key foundations of the CLAS and CLAS12 physics programs. Cross section and polarization data from CLAS have allowed a detailed understanding of the spectrum and structure of most $N^*$ states up to 1.8~GeV, and photo- and electroproduction data from the $KY$ channels are essential for $W > 1.6$~GeV. CLAS $KY$ photoproduction data, in particular the polarization observables, have been decisive in establishing several new $N^*$ states, and the recent extension of the $C_x$, $C_z$ data to $W = 3.3$~GeV provides new constraints on the reaction models over a much broader kinematic range. The CLAS12 $N^*$ program is extending these studies to $Q^2$ up to 12~GeV$^2$, and the first CLAS12 $KY$ polarization results clearly show that the current reaction models do not adequately describe $KY$ electroproduction. The high-statistics RG-K datasets, whose analysis is underway, will enable fully multi-dimensional measurements of the $KY$ structure functions and polarization observables. Together with the ongoing development of reaction models, these data will provide important input to address the nature of hadron mass and the emergence of $N^*$ states in the transition from the strong to the perturbative QCD regime, complementing studies of the structure of the pion and kaon~\cite{Achenbach:2025kfx}.

\backmatter

\section*{Acknowledgements}
The author thanks the organizers of $N^*$2026 for the opportunity to provide an invited talk and for a stimulating workshop.

\section*{Declarations}

\textbf{Funding.} This work was supported by the U.S. Department of Energy, Office of Science, Office of Nuclear Physics under contract 89243126CSC000213.

\noindent\textbf{Competing interests.} The author declares no competing interests.

\noindent\textbf{Data availability.} Published data are available in the cited references. The preliminary results shown here are not yet publicly available.

\bibliography{carman_nstar2026}

@article{Aznauryan:2011qj,
	author = "Aznauryan, I. G. and Burkert, V. D.",
	title = "{Electroexcitation of Nucleon Resonances}",
	reportNumber = "JLAB-PHY-11-1409",
	doi = "10.1016/j.ppnp.2011.08.001",
	journal = "Prog. Part. Nucl. Phys.",
	volume = "67",
	pages = "1--54",
	year = "2012"
}

@article{Carman:2020qmb,
    author = "Carman, D. S. and Joo, K. and Mokeev, V. I.",
    title = "{Strong QCD Insights from Excited Nucleon Structure Studies with CLAS and CLAS12}",
    reportNumber = "JLAB-PHY-20-3215, DOE/OR/23177-4992",
    doi = "10.1007/s00601-020-01563-3",
    journal = "Few Body Syst.",
    volume = "61",
    number = "3",
    pages = "29",
    year = "2020"
}

@article{CLAS:2003umf,
    author = "Mecking, B. A. and others",
    collaboration = "CLAS",
    title = "{The CEBAF Large Acceptance Spectrometer (CLAS)}",
    reportNumber = "JLAB-PHY-03-01",
    doi = "10.1016/S0168-9002(03)01001-5",
    journal = "Nucl. Instrum. Meth. A",
    volume = "503",
    pages = "513--553",
    year = "2003"
}

@article{Burkert:2020akg,
    author = "Burkert, V. D. and others",
    title = "{The CLAS12 Spectrometer at Jefferson Laboratory}",
    doi = "10.1016/j.nima.2020.163419",
    journal = "Nucl. Instrum. Meth. A",
    volume = "959",
    pages = "163419",
    year = "2020",
    note = "(CLAS Collaboration)"
}

@article{Mart:2026tyg,
    author = "Mart, Terry and Djaja, Jovan Alfian and Carman, Daniel S.",
    title = "{Electromagnetic Production of Kaons on the Nucleon}",
    reportNumber = "JLAB-PHY-26-4599",
    doi = "10.1016/j.ppnp.2026.104252",
    journal = "Prog. Part. Nucl. Phys.",
    volume = "150",
    pages = "104252",
    year = "2026"
}

@article{CLAS:2003zrd,
	author = "McNabb, J. W. C. and others",
	collaboration = "CLAS Collaboration",
	title = "{Hyperon Photoproduction in the Nucleon Resonance Region}",
	reportNumber = "JLAB-PHY-03-178",
	doi = "10.1103/PhysRevC.69.042201",
	journal = "Phys. Rev. C",
	volume = "69",
	pages = "042201",
	year = "2004",
    note = "(CLAS Collaboration)"
}

@article{CLAS:2006pde,
	author = "Bradford, R. K. and others",
	collaboration = "CLAS Collaboration",
	title = "{First Measurement of Beam-Recoil Observables $C_x$ and $C_z$ in Hyperon Photoproduction}",
	reportNumber = "JLAB-PHY-06-587",
	doi = "10.1103/PhysRevC.75.035205",
	journal = "Phys. Rev. C",
	volume = "75",
	pages = "035205",
	year = "2007",
    note = "(CLAS Collaboration)"
}

@article{CLAS:2005lui,
	author = "Bradford, R. and others",
	collaboration = "CLAS Collaboration",
	title = "{Differential Cross Sections for $\gamma + p \to K^+ + Y$ for $\Lambda$ and $\Sigma^0$ Hyperons}",
	reportNumber = "DAPNIA-06-05, JLAB-PHY-05-409",
	doi = "10.1103/PhysRevC.73.035202",
	journal = "Phys. Rev. C",
	volume = "73",
	pages = "035202",
	year = "2006",
    note = "(CLAS Collaboration)"
}

@article{CLAS:2009rdi,
	author = "McCracken, M. E. and others",
	collaboration = "CLAS Collaboration",
	title = "{Differential Cross Section and Recoil Polarization Measurements for the $\gamma p \to K^+ \Lambda$ Reaction Using CLAS at Jefferson Lab}",
	reportNumber = "JLAB-PHY-09-1103",
	doi = "10.1103/PhysRevC.81.025201",
	journal = "Phys. Rev. C",
	volume = "81",
	pages = "025201",
	year = "2010",
    note = "(CLAS Collaboration)"
}

@article{CLAS:2010aen,
	author = "Dey, B. and others",
	collaboration = "CLAS Collaboration",
	title = "{Differential Cross Sections and Recoil Polarizations for the Reaction $\gamma p \to K^+ \Sigma^0$}",
	reportNumber = "JLAB-PHY-10-1183",
	doi = "10.1103/PhysRevC.82.025202",
	journal = "Phys. Rev. C",
	volume = "82",
	pages = "025202",
	year = "2010",
    note = "(CLAS Collaboration)"
}

@article{CLAS:2024bzi,
	author = "Clark, L. and others",
	collaboration = "CLAS Collaboration",
	title = "{Photoproduction of the $\Sigma^+$ Hyperon Using Linearly Polarized Photons with CLAS}",
	doi = "10.1103/PhysRevC.111.025204",
	journal = "Phys. Rev. C",
	volume = "111",
	number = "2",
	pages = "025204",
	year = "2025",
    note = "(CLAS Collaboration)"
}

@article{CLAS:2025azh,
    author = "Adhikari, S. and others",
    collaboration = "CLAS Collaboration",
    title = "{Measurement of Beam-Recoil Observables $C_x$ and $C_z$ for $K^+\Lambda$ Photoproduction}",
    reportNumber = "JLAB-PHY-25-4487",
    doi = "https://doi.org/10.1103/1q5m-x849",
    journal = "Phys. Rev. C",
    volume = "112",
    number = "6",
    pages = "065211",
    year = "2025",
    note = "(CLAS Collaboration)"
}

@article{CLAS:2016wrl,
	author = "Paterson, C. A. and others",
	collaboration = "CLAS Collaboration",
	title = "{Photoproduction of $\Lambda$ and $\Sigma^0$ Hyperons Using Linearly Polarized Photons}",
	reportNumber = "JLAB-PHY-16-2293",
	doi = "10.1103/PhysRevC.93.065201",
	journal = "Phys. Rev. C",
	volume = "93",
	number = "6",
	pages = "065201",
	year = "2016",
    note = "(CLAS Collaboration)"
}

@article{CLAS:2006ogr,
	author = "Ambrozewicz, P. and others",
	collaboration = "CLAS Collaboration",
	title = "{Separated Structure Functions for the Exclusive Electroproduction of $K^+ \Lambda$ and $K^+ \Sigma^0$ Final States}",
	reportNumber = "JLAB-PHY-06-576",
	doi = "10.1103/PhysRevC.75.045203",
	journal = "Phys. Rev. C",
	volume = "75",
	pages = "045203",
	year = "2007",
    note = "(CLAS Collaboration)"
}

@article{CLAS:2008agj,
	author = "Nasseripour, R. and others",
	collaboration = "CLAS Collaboration",
	title = "{Polarized Structure Function $\sigma_{\rm LT'}$ for $p(\vec{e},e'K^+)\Lambda$ in the Nucleon Resonance Region}",
	reportNumber = "IRFU-08-26, JLAB-PHY-08-772",
	doi = "10.1103/PhysRevC.77.065208",
	journal = "Phys. Rev. C",
	volume = "77",
	pages = "065208",
	year = "2008",
    note = "(CLAS Collaboration)"
}

@article{Carman:2012qj,
	author = "Carman, D. S. and others",
	collaboration = "CLAS Collaboration",
	title = "{Separated Structure Functions for Exclusive $K^+\Lambda$ and $K^+\Sigma^0$ Electroproduction at 5.5 GeV with CLAS}",
	reportNumber = "JLAB-PHY-13-4",
	doi = "10.1103/PhysRevC.87.025204",
	journal = "Phys. Rev. C",
	volume = "87",
	number = "2",
	pages = "025204",
	year = "2013",
    note = "(CLAS Collaboration)"
}

@article{CLAS:2009sbn,
	author = "Carman, D. S. and others",
	collaboration = "CLAS Collaboration",
	title = "{Beam-Recoil Polarization Transfer in the Nucleon Resonance Region in the Exclusive $\vec{e} p \to e'K^+\vec{\Lambda}$ and $\vec{e}p \to e'K^+\vec{\Sigma}^0$ Reactions at CLAS}",
	reportNumber = "JLAB-PHY-09-967",
	doi = "10.1103/PhysRevC.79.065205",
	journal = "Phys. Rev. C",
	volume = "79",
	pages = "065205",
	year = "2009",
    note = "(CLAS Collaboration)"
}

@article{Raue:2004us,
	author = "Raue, Brian A. and Carman, Daniel S.",
	title = "{Ratio of $\sigma_{\rm L}/\sigma_{\rm T}$ for $p(e,e'K^+)\Lambda$ Extracted from Polarization Transfer}",
	reportNumber = "JLAB-PHY-06-07",
	doi = "10.1103/PhysRevC.71.065209",
	journal = "Phys. Rev. C",
	volume = "71",
	pages = "065209",
	year = "2005"
}

@article{CLAS:2014udv,
    author = "Gabrielyan, M. and others",
    collaboration = "CLAS Collaboration",
    title = "{Induced Polarization of $\Lambda(1116)$ in Kaon Electroproduction}",
    reportNumber = "JLAB-PHY-14-1898",
    doi = "10.1103/PhysRevC.90.035202",
    journal = "Phys. Rev. C",
    volume = "90",
    number = "3",
    pages = "035202",
    year = "2014",
    note = "(CLAS Collaboration)"
}

@article{CLAS:2002zlc,
	author = "Carman, D. S. and others",
	collaboration = "CLAS Collaboration",
	title = "{First Measurement of Transferred Polarization in the Exclusive $\vec{e} p \to e'K^+ \vec{\Lambda}$ Reaction}",
	reportNumber = "JLAB-PHY-02-137",
	doi = "10.1103/PhysRevLett.90.131804",
	journal = "Phys. Rev. Lett.",
	volume = "90",
	pages = "131804",
	year = "2003",
    note = "(CLAS Collaboration)"
}

@article{Knochlein:1995qz,
	author = "Kn{\"o}chlein, G. and Drechsel, D. and Tiator, L.",
	title = "{Photoproduction and Electroproduction of $\eta$ Mesons}",
	reportNumber = "MKPH-T-95-02",
	doi = "10.1007/BF01289506",
	journal = "Z. Phys. A",
	volume = "352",
	pages = "327--343",
	year = "1995"
}

@article{Loring:2001kx,
    author = "L{\"o}ring, Ulrich and Metsch, Bernard C. and Petry, Herbert R.",
    title   = "{The Light Baryon Spectrum in a Relativistic Quark Model with Instanton-Induced Quark Forces: The Non-strange Baryon Spectrum and Ground States}",
    reportNumber = "TK-01-06",
    doi = "10.1007/s100500170105",
    journal = "Eur. Phys. J. A",
    volume = "10",
    pages = "395--446",
    year = "2001"
}

@article{Dudek:2012ag,
    author = "Dudek, Jozef J. and Edwards, Robert G.",
    title = "{Hybrid Baryons in QCD}",
    reportNumber = "JLAB-THY-12-1479",
    doi = "10.1103/PhysRevD.85.054016",
    journal = "Phys. Rev. D",
    volume = "85",
    pages = "054016",
    year = "2012"
}

@article{PDG:2024,
  author = {Navas, S. and others},
  title = "{Review of Particle Physics}",
  collaboration = {Particle Data Group},
  journal = {Phys. Rev. D},
  volume = {110},
  issue = {3},
  pages = {030001},
  numpages = {5},
  year = {2024},
  month = {Aug},
  publisher = {American Physical Society},
  doi = {10.1103/PhysRevD.110.030001},
  url = {https://link.aps.org/doi/10.1103/PhysRevD.110.030001},
  note = "{(Particle Data Group)}"
}

@article{Anisovich:2011fc,
    author = "Anisovich, A. V. and Beck, R. and Klempt, E. and Nikonov, V. A. and Sarantsev, A. V. and Thoma, U.",
    title = "{Properties of Baryon Resonances from a Multichannel Partial Wave Analysis}",
    doi = "10.1140/epja/i2012-12015-8",
    journal = "Eur. Phys. J. A",
    volume = "48",
    pages = "15",
    year = "2012"
}

@article{Nikonov:2007br,
    author = "Nikonov, V. A. and Anisovich, A. V. and Klempt, E. and Sarantsev, A. V. and Thoma, U.",
    title = "{Further Evidence for N(1900) $P_{13}$ from Photoproduction of Hyperons}",
    doi = "10.1016/j.physletb.2008.03.004",
    journal = "Phys. Lett. B",
    volume = "662",
    pages = "245--251",
    year = "2008"
}

@article{Mokeev:2015lda,
    author = "Mokeev, V. I. and others",
    title = "{New Results from the Studies of the $N(1440)1/2^+$, $N(1520)3/2^-$, and $\Delta(1620)1/2^-$ Resonances in Exclusive $ep \to e'p' \pi^+ \pi^-$ Electroproduction with the CLAS Detector}",
    reportNumber = "JLAB-PHY-15-2137",
    doi = "10.1103/PhysRevC.93.025206",
    journal = "Phys. Rev. C",
    volume = "93",
    number = "2",
    pages = "025206",
    year = "2016"
}

@article{Mart:1999ed,
	author = "Mart, T. and Bennhold, C.",
	title = "{Evidence for a Missing Nucleon Resonance in Kaon Photoproduction}",
	doi = "10.1103/PhysRevC.61.012201",
	journal = "Phys. Rev. C",
	volume = "61",
	pages = "012201",
	year = "1999"
}

@article{Djaja:2025hzz,
    author = "Djaja, Jovan Alfian and Mart, Terry",
    title = "{New Isobar Models for $K^+\Lambda$ Electroproduction}",
    doi = "10.1088/1742-6596/3139/1/012066",
    journal = "J. Phys. Conf. Ser.",
    volume = "3139",
    number = "1",
    pages = "012066",
    year = "2025"
}

@article{Skoupil:2018vdh,
	author = "Skoupil, D. and Byd{\v{z}}ovsk{\'y}, P.",
	title = "{Photo- and Electroproduction of $K^+\Lambda$ with Unitarity-Restored Isobar Model}",
	doi = "10.1103/PhysRevC.97.025202",
	journal = "Phys. Rev. C",
	volume = "97",
	number = "2",
	pages = "025202",
	year = "2018"
}

@article{Corthals:2005ce,
	author = "Corthals, T. and Ryckebusch, J. and Van Cauteren, T.",
	title = "{Forward-Angle $K^+\Lambda$ Photoproduction in a Regge-Plus-Resonance Approach}",
	doi = "10.1103/PhysRevC.73.045207",
	journal = "Phys. Rev. C",
	volume = "73",
	pages = "045207",
	year = "2006"
}

@article{Corthals:2007kc,
    author = "Corthals, T. and Van Cauteren, T. and Van Craeyveld, P. and Ryckebusch, J. and Ireland, D. G.",
    title = "{Electroproduction of Kaons from the Proton in a Regge-Plus-Resonance Approach}",
    doi = "10.1016/j.physletb.2007.09.036",
    journal = "Phys. Lett. B",
    volume = "656",
    pages = "186--192",
    year = "2007"
}

@article{Cruz:2012bv,
	author = "De Cruz, Lesley and Ryckebusch, Jan and Vrancx, Tom and Vancraeyveld, Pieter",
	title = "{Bayesian Analysis of Kaon Photoproduction with the Regge-Plus-Resonance Model}",
	doi = "10.1103/PhysRevC.86.015212",
	journal = "Phys. Rev. C",
	volume = "86",
	pages = "015212",
	year = "2012"
}

@article{Ronchen:2012eg,
    author = "R{\"o}nchen, D. and D{\"o}ring, M. and Huang, F. and Haberzettl, H. and Haidenbauer, J. and Hanhart, C. and Krewald, S. and Mei{\ss}ner, U. -G. and Nakayama, K.",
    title = "{Coupled-Channel Dynamics in the Reactions $\pi N \to \pi N$, $\eta N$, $K \Lambda$, $K \Sigma$}",
    doi = "10.1140/epja/i2013-13044-5",
    journal = "Eur. Phys. J. A",
    volume = "49",
    pages = "44",
    year = "2013"
}

@article{Ronchen:2022hqk,
	author = {R{\"o}nchen, Deborah and D{\"o}ring, Michael and Mei{\ss}ner, Ulf-G. and Shen, Chao-Wei},
	title = "{Light Baryon Resonances from a Coupled-Channel Study Including $K \Sigma$ Photoproduction}",
	reportNumber = "JLAB-THY-22-3667",
	doi = "10.1140/epja/s10050-022-00852-1",
	journal = "Eur. Phys. J. A",
	volume = "58",
	number = "11",
	pages = "229",
	year = "2022"
}

@article{Mai:2023cbp,
    author = {Mai, M. and Hergenrather, J. and D{\"o}ring, M. and Mart, T. and Mei{\ss}ner, Ulf-G. and R{\"o}nchen, D. and Workman, R.},
    collaboration = {J{\"u}lich{\textendash}Bonn{\textendash}Washington},
    title = "{Inclusion of $K \Lambda$ Electroproduction Data in a Coupled Channel Analysis}",
    reportNumber = "JLAB-THY-23-3888",
    doi = "10.1140/epja/s10050-023-01188-0",
    journal = "Eur. Phys. J. A",
    volume = "59",
    number = "12",
    pages = "286",
    year = "2023"
}

@article{Wang:2024byt,
    author = {Wang, Yu-Fei and D{\"o}ring, Michael and Hergenrather, Jackson and Mai, Maxim and Mart, Terry and Mei{\ss}ner, Ulf-G. and R{\"o}nchen, Deborah and Workman, Ronald},
    collaboration = {J{\"u}lich-Bonn-Washington},
    title = "{Global Data-Driven Determination of Baryon Transition Form Factors}",
    reportNumber = "JLAB-THY-24-4016",
    doi = "10.1103/PhysRevLett.133.101901",
    journal = "Phys. Rev. Lett.",
    volume = "133",
    number = "10",
    pages = "101901",
    year = "2024"
}

@article{CLAS:2022yzd,
	author = "Carman, D. S. and others",
    collaboration = "CLAS Collaboration",
	title = "{Beam-Recoil Transferred Polarization in $K^+Y$ Electroproduction in the Nucleon Resonance Region with CLAS12}",
	reportNumber = "JLAB-PHY-22-3560",
	doi = "10.1103/PhysRevC.105.065201",
	journal = "Phys. Rev. C",
	volume = "105",
	number = "6",
	pages = "065201",
	year = "2022",
    note = "(CLAS Collaboration)"
}

@article{CLAS:2025vkn,
	author = "Carman, D. S. and others",
	collaboration = "CLAS Collaboration",
	title = "{Recoil Polarization in $K^+Y$ Electroproduction in the Nucleon Resonance Region with CLAS12}",
	reportNumber = "JLAB-PHY-25-4325",
	doi = "10.1103/nhvq-7fv7",
	journal = "Phys. Rev. C",
	volume = "112",
	number = "3",
	pages = "035206",
	year = "2025",
    note = "(CLAS Collaboration)"
}

@article{Achenbach:2025kfx,
    author = "Achenbach, Patrick and Carman, Daniel S. and Gothe, Ralf W. and Joo, Kyungseon and Mokeev, Victor I. and Roberts, Craig D.",
    title = "{Electroexcitation of Nucleon Resonances and Emergence of Hadron Mass}",
    reportNumber = "JLAB-PHY-25-4339, NJU-INP 102/25",
    doi = "10.3390/sym17071106",
    journal = "Symmetry",
    volume = "17",
    number = "7",
    pages = "1106",
    year = "2025"
}

@article{Carman:2023zke,
    author = "Carman, Daniel S. and Gothe, Ralf W. and Mokeev, Victor I. and Roberts, Craig D.",
    title = "{Nucleon Resonance Electroexcitation Amplitudes and Emergent Hadron Mass}",
    reportNumber = "JLAB-PHY-23-3744, NJU-INP 069/23",
    doi = "10.3390/particles6010023",
    journal = "Particles",
    volume = "6",
    number = "1",
    pages = "416--439",
    year = "2023"
}

@misc{e1216010a,
  author       = {{JLab Experiment E12-16-010A}},
  title        = "{Nucleon Resonance Structure Studies Via Exclusive $KY$ Electroproduction at 6.6~GeV and 8.8~GeV}",
  note         = {Spokespersons: D.~S. Carman, V.~I. Mokeev, and R.~W. Gothe}
}

@misc{e1206108a,
  author       = {{JLab Experiment E12-06-108A}},
  title        = "{Exclusive $N^* \to KY$ Studies with CLAS12}",
  note         = {Spokespersons: D.~S. Carman, V.~I. Mokeev, and R.~W. Gothe}
}

@misc{e1216010,
  author       = {{JLab Experiment E12-16-010}},
  title        = "{A Search for Hybrid Baryons in Hall B with CLAS12}",
  note         = {Spokespersons: A. D'Angelo, V.~D. Burkert, D.~S. Carman, E. Golovatch, R.~W. Gothe, and V.~I. Mokeev}
}

@inproceedings{Isgur:2000ad,
    author = "Isgur, Nathan",
    title = "{Why $N^*$s are Important}",
    booktitle = {Excited Nucleons and Hadronic Structure - NSTAR2000 Proceedings},
    eprint = "nucl-th/0007008",
    archivePrefix = "arXiv",
    reportNumber = "JLAB-THY-00-20",
    pages = "403",
    month = "7",
    year = "2000"
}

@article{Li:1991yba,
    author = "Li, Zhen-Ping and Burkert, Volker and Li, Zhu-Jun",
    title = "{Electroproduction of the Roper Resonance as a Hybrid State}",
    reportNumber = "CEBAF-PR-91-32, UTK-91-07",
    doi = "10.1103/PhysRevD.46.70",
    journal = "Phys. Rev. D",
    volume = "46",
    pages = "70--74",
    year = "1992"
}

@article{CLAS:2009ces,
    author = "Aznauryan, I. G. and others",
    collaboration = "CLAS Collaboration",
    title = "{Electroexcitation of Nucleon Resonances from CLAS Data on Single Pion Electroproduction}",
    reportNumber = "JLAB-PHY-09-1067",
    doi = "10.1103/PhysRevC.80.055203",
    journal = "Phys. Rev. C",
    volume = "80",
    pages = "055203",
    year = "2009",
    note = "(CLAS Collaboration)"
}

@article{CLAS:2012wxw,
    author = "Mokeev, V. I. and others",
    collaboration = "CLAS Collaboration",
    title = "{Experimental Study of the $P_{11}(1440)$ and $D_{13}(1520)$ Resonances from CLAS Data on $ep \to e'\pi^+ \pi^- p'$}",
    reportNumber = "JLAB-PHY-12-1530",
    doi = "10.1103/PhysRevC.86.035203",
    journal = "Phys. Rev. C",
    volume = "86",
    pages = "035203",
    year = "2012",
    note = "(CLAS Collaboration)"
}

@article{Mokeev:2023zhq,
    author = "Mokeev, V. I. and Achenbach, P. and Burkert, V. D. and Carman, D. S. and Gothe, R. W. and Hiller Blin, A. N. and Isupov, E. L. and Joo, K. and Neupane, K. and Trivedi, A.",
    title = "{First Results on Nucleon Resonance Electroexcitation Amplitudes from $ep\to e'\pi^+\pi^-p'$ Cross Sections at $W$ = 1.4 -- 1.7 GeV and $Q^2$ = 2.0 -- 5.0 GeV$^2$}",
    reportNumber = "JLAB-PHY-23-3865",
    doi = "10.1103/PhysRevC.108.025204",
    journal = "Phys. Rev. C",
    volume = "108",
    number = "2",
    pages = "025204",
    year = "2023"
}

@article{CLAS:2009tyz,
    author = "Dugger, M. and others",
    collaboration = "CLAS Collaboration",
    title = "{$\pi^+$ Photoproduction on the Proton for Photon Energies from 0.725 to 2.875 GeV}",
    reportNumber = "JLAB-PHY-09-939",
    doi = "10.1103/PhysRevC.79.065206",
    journal = "Phys. Rev. C",
    volume = "79",
    pages = "065206",
    year = "2009",
    note = "(CLAS Collaboration)"
}

@article{Mokeev:2025hhe,
   author  = {Mokeev, V. I. and Carman, D. S.},
   title   = "{Roper Resonance Structure and Exploration of Emergent Hadron Mass from {CLAS} Electroproduction Data}",
   reportNumber = "JLAB-PHY-26-4328",
   journal = {Acta Phys. Polon. B {\bfseries 57}, 2-A5},
   year    = {2026},
   doi     = {10.5506/APhysPolB.57.2-A5}
}

@article{Aznauryan:2012ec,
    author = "Aznauryan, I. G. and Burkert, V. D.",
    title = "{Nucleon Electromagnetic Form Factors and Electroexcitation of Low Lying Nucleon Resonances in a Light-Front Relativistic Quark Model}",
    reportNumber = "JLAB-PHY-12-1485",
    doi = "10.1103/PhysRevC.85.055202",
    journal = "Phys. Rev. C",
    volume = "85",
    pages = "055202",
    year = "2012"
}

@article{Obukhovsky:2013fpa,
    author = "Obukhovsky, Igor T. and Faessler, Amand and Gutsche, Thomas and Lyubovitskij, Valery E.",
    title = "{Electromagnetic Structure of the Nucleon and the Roper Resonance in a Light-Front Quark Approach}",
    doi = "10.1103/PhysRevD.89.014032",
    journal = "Phys. Rev. D",
    volume = "89",
    number = "1",
    pages = "014032",
    year = "2014"
}

@article{Santopinto:2012nq,
    author = "Santopinto, E. and Giannini, M. M.",
    title = "{Systematic Study of Longitudinal and Transverse Helicity Amplitudes in the Hypercentral Constituent Quark Model}",
    doi = "10.1103/PhysRevC.86.065202",
    journal = "Phys. Rev. C",
    volume = "86",
    pages = "065202",
    year = "2012"
}

@article{Bydzovsky:2019hgn,
    author = "Byd{\v{z}}ovsk{\'y}, Petr and Skoupil, Dalibor",
    title = "{Photoproduction of $K^{+}\Lambda$ with a Regge-Plus-Resonance Model}",
    doi = "10.1103/PhysRevC.100.035202",
    journal = "Phys. Rev. C",
    volume = "100",
    number = "3",
    pages = "035202",
    year = "2019"
}

@article{Petrellis:2024ybj,
    author = "Petrellis, D. and Skoupil, D.",
    title = "{Photoproduction of $K^+\Sigma^0$ within the Isobar Model}",
    doi = "10.1103/PhysRevC.110.065204",
    journal = "Phys. Rev. C",
    volume = "110",
    number = "6",
    pages = "065204",
    year = "2024"
}

@article{Kamano:2013iva,
    author = "Kamano, H. and Nakamura, S. X. and Lee, T. -S. H. and Sato, T.",
    title = "{Nucleon Resonances within a Dynamical Coupled-Channels Model of $\pi N$ and $\gamma N$ Reactions}",
    doi = "10.1103/PhysRevC.88.035209",
    journal = "Phys. Rev. C",
    volume = "88",
    number = "3",
    pages = "035209",
    year = "2013"
}

@article{Kamano:2016bgm,
    author = "Kamano, H. and Nakamura, S. X. and Lee, T. S. H. and Sato, T.",
    title = "{Isospin Decomposition of $\gamma N \to N^*$ Transitions within a Dynamical Coupled-Channels Model}",
    reportNumber = "KEK-TH-1902, J-PARC-TH-0051",
    doi = "10.1103/PhysRevC.94.015201",
    journal = "Phys. Rev. C",
    volume = "94",
    number = "1",
    pages = "015201",
    year = "2016"
}

@article{Briscoe:2023gmb,
    author = "Briscoe, William J. and Schmidt, Axel and Strakovsky, Igor and Workman, Ron L. and \v{S}varc, Alfred",
    collaboration = "SAID Group",
    title = "{Extended SAID Partial-Wave Analysis of Pion Photoproduction}",
    doi = "10.1103/PhysRevC.108.065205",
    journal = "Phys. Rev. C",
    volume = "108",
    number = "6",
    pages = "065205",
    year = "2023"
}

@article{Burkert:2025coj,
    author = "Burkert, Volker and Eichmann, Gernot and Klempt, Eberhard",
    title = "{The Impact of $\gamma N$ and $\gamma^* N$ Interactions on our Understanding of Nucleon Excitations}",
    reportNumber = "JLAB-PHY-25-4380",
    doi = "10.1016/j.ppnp.2025.104214",
    journal = "Prog. Part. Nucl. Phys.",
    volume = "146",
    pages = "104214",
    year = "2026"
}

@article{Clymton:2021wof,
    author = "Clymton, S. and Mart, T.",
    title = "{Extracting the Pole and Breit-Wigner Properties of Nucleon and $\Delta$ Resonances from the $\gamma N \to K\Sigma$ Photoproduction}",
    doi = "10.1103/PhysRevD.104.056015",
    journal = "Phys. Rev. D",
    volume = "104",
    number = "5",
    pages = "056015",
    year = "2021"
}

@article{Luthfiyah:2021yqe,
    author = "Luthfiyah, N. H. and Mart, T.",
    title = "{Role of the High-Spin Nucleon and $\Delta$ Resonances in the $K\Lambda$ and $K\Sigma$ Photoproduction off the Nucleon}",
    doi = "10.1103/PhysRevD.104.076022",
    journal = "Phys. Rev. D",
    volume = "104",
    pages = "076022",
    year = "2021"
}

@article{David:1995pi,
    author = "David, J. C. and Fayard, C. and Lamot, G. H. and Saghai, B.",
    title = "{Electromagnetic Production of Associated Strangeness}",
    reportNumber = "DAPNIA-SPHN-95-52, LYCEN-9605",
    doi = "10.1103/PhysRevC.53.2613",
    journal = "Phys. Rev. C",
    volume = "53",
    pages = "2613--2637",
    year = "1996"
}

@article{Mizutani:1997sd,
    author = "Mizutani, T. and Fayard, C. and Lamot, G. H. and Saghai, B.",
    title = "{Off-Shell Effects in the Electromagnetic Production of Strangeness}",
    reportNumber = "DAPNIA-SPHN-97-65, LYCEN-9753",
    doi = "10.1103/PhysRevC.58.75",
    journal = "Phys. Rev. C",
    volume = "58",
    pages = "75--90",
    year = "1998"
}

@article{Mart:2000jv,
    author = "Mart, T.",
    title = "{Role of $P_{13}(1720)$ in $K\Sigma$ Photoproduction}",
    doi = "10.1103/PhysRevC.62.038201",
    journal = "Phys. Rev. C",
    volume = "62",
    pages = "038201",
    year = "2000"
}

@misc{jland,
    author = {Landwersiek, Jessica},
    title = {Florida International University},
    institution = {Florida International University},
    year = {2024},
    note = {Private Communication}
}

@article{E93018:2002cpu,
    author = "Mohring, R. M. and others",
    collaboration = "E93018",
    title = "{Separation of the Longitudinal and Transverse Cross-Sections in the $p(e,e'K^+)\Lambda$ and $p(e,e'K^+)\Sigma^0$ Reactions}",
    reportNumber = "JLAB-PHY-02-95",
    doi = "10.1103/PhysRevC.67.055205",
    journal = "Phys. Rev. C",
    volume = "67",
    pages = "055205",
    year = "2003"
}

@article{Bebek:1977bv,
    author = "Bebek, C. J. and Browman, A. and Brown, C. N. and Hanson, K. M. and Kline, R. V. and Larson, D. and Pipkin, F. M. and Raither, S. W. and Silverman, A. and Sisterson, L. K.",
    title = "{Scalar-Transverse Separation of Electroproduced $K^+\Lambda$ and $K^+\Sigma^0$ Final States}",
    reportNumber = "Print-77-0117 (CORNELL)",
    doi = "10.1103/PhysRevD.15.3082",
    journal = "Phys. Rev. D",
    volume = "15",
    pages = "3082",
    year = "1977"
}

\end{document}